\documentclass[11pt,reqno]{amsart}
\usepackage[T1]{fontenc}
\usepackage{lmodern}
\usepackage{amsmath,amssymb,amsthm,mathtools}
\usepackage{enumitem}
\usepackage{booktabs}
\usepackage{longtable}
\usepackage{array}
\usepackage[margin=1.15in]{geometry}
\usepackage[colorlinks=true,linkcolor=blue,citecolor=blue,urlcolor=blue]{hyperref}
\usepackage{graphicx}

\numberwithin{equation}{section}
\newtheorem{theorem}{Theorem}[section]
\newtheorem{proposition}[theorem]{Proposition}
\newtheorem{lemma}[theorem]{Lemma}
\newtheorem{corollary}[theorem]{Corollary}

\theoremstyle{definition}
\newtheorem{definition}[theorem]{Definition}
\newtheorem{example}[theorem]{Example}

\theoremstyle{remark}
\newtheorem{remark}[theorem]{Remark}

\newcommand{\Tor}{\operatorname{Tor}}
\newcommand{\Ext}{\operatorname{Ext}}
\newcommand{\Hom}{\operatorname{Hom}}
\newcommand{\Free}{\operatorname{Free}}
\newcommand{\ab}{\operatorname{ab}}
\newcommand{\rk}{\operatorname{rank}}

\newcommand{\im}{\operatorname{im}}

\newcommand{\Reg}{\operatorname{Reg}}

\newcommand{\ZZ}{\mathbb{Z}}
\newcommand{\QQ}{\mathbb{Q}}
\newcommand{\RR}{\mathbb{R}}
\newcommand{\FF}{\mathbb{F}}
\newcommand{\eps}{\varepsilon}

\newcommand{\ot}{\otimes}

\newcommand{\td}{\tilde d}

\newcommand{\End}{\operatorname{End}}
\newcommand{\vin}{\mathrm{in}}
\newcommand{\vout}{\mathrm{out}}

\begin{document}

\title{Persistent Tor of Quivers}

\author{Kaiyue He \and Guo-Wei Wei}
\thanks{University of Georgia, \texttt{kaiyue.he@uga.edu} (corresponding author) and \texttt{Guowei.Wei@uga.edu}.}

\begin{abstract}
Data on a network often consist of a linear map for every arrow of a quiver. Two paths with the same source and target then give two composite maps, and when the maps come from measurements, the composites agree only approximately. We ask at which tolerance they agree. For each tolerance, we impose on the path algebra the relations between pairs of parallel paths that agree at that tolerance, and we follow the Tor groups of the resulting algebras as the tolerance grows. This yields a barcode, the persistent Tor of the quiver. We prove that the barcode is stable under perturbations of the data and that it is not determined by the numbers of classes of paths. In degree one, with constant coefficients, a bar is a cycle of the underlying graph formed by two parallel paths, and it ends at the tolerance at which the two paths agree. In degree two, with coefficients in simple modules, a bar is a relation between two paths that does not follow from relations between shorter paths. At a fixed tolerance, these groups are described by results of Webb; our results concern their dependence on the tolerance. We work out an example from the calibration of quantum gates: two matrices on a quiver and a copy of them with errors. The long bars of degree two recover the identities between products of the exact matrices, and each identity receives a basis-independent measure of its violation. Finally, we outline applications to freight transport, materials synthesis, and quantum simulation.
\end{abstract}

\maketitle

\section{Introduction}\label{sec:intro}

A quiver is a directed graph in which several arrows may join the same two
vertices, and a representation of a quiver assigns a
vector space to every vertex and a linear map to every arrow. Data often
have this form. The vertices are the states of a system, or the places where
something is measured, and the arrows are the operations that lead from one
to the next. A path in the quiver is then a sequence of operations, and it
gives a composite map. Two paths with the same source and the same target
are two ways to get from one vertex to another. In an ideal model the two
composite maps are often equal. Such an equation is a relation, and the
representations that satisfy a set of relations are the modules over a
quotient of the path algebra. This is the setting of the representation
theory of algebras.

When maps come from measurements, or are known only up to an error, such
an equation holds at best approximately. The two composite maps then differ
by some amount, and an arbitrarily small change of the maps can destroy
every exact equation between them. So the question is not whether two paths
agree, but at which tolerance they do. An invariant that answers this
question should meet three requirements if it is to be used on data. It
should be computable. It should be stable, that is, a small change of the
data should change it by a small amount. Last but not least, it needs to be 
interpretable : one should be able to say what it means in terms of the data.

\begin{figure}[t]
\centering
\includegraphics{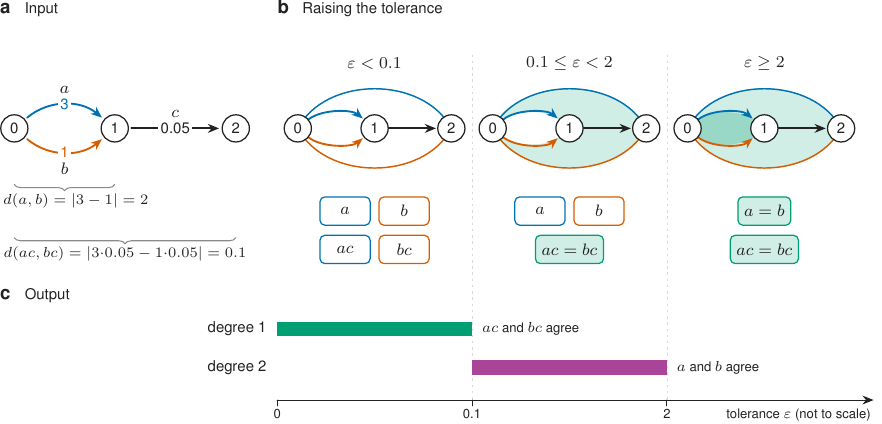}
\caption{The smallest example with bars of two kinds
(Example~\ref{ex:hidden}). \textbf{a}, The input: a quiver with two parallel
arrows $a$, $b$ and an arrow $c$, and the number $d$ for each pair of
parallel paths. \textbf{b}, The classes of paths for three ranges of the
tolerance $\eps$. From $0.1$ on the paths $ac$ and $bc$ agree, and from $2$
on $a$ and $b$ agree. \textbf{c}, The barcode. The bar of degree $1$, with
constant coefficients, is the cycle formed by $a$ and $b$. It ends when the
two paths from $0$ to $2$ agree. The bar of degree $2$, with coefficients in
the simple modules at the vertices $0$ and $2$, is the relation $ac=bc$. It
ends when this relation follows from the relation $a=b$ between shorter
paths.}\label{fig:overview}
\end{figure}

In this paper, we propose and study such an invariant. The input is a
finite quiver without oriented cycles, together with a number for every pair
of parallel paths that says by how much the two paths disagree. For matrices
this number is the norm of the difference of the two composite maps. We
assume only that it is symmetric and nonnegative. For a given tolerance we
impose the relation that two parallel paths are equal whenever they disagree
by at most this tolerance. We call these relations \emph{quasi commutativity
relations}: an equation $p = q$ between parallel paths is a commutativity
relation, and here it is imposed only up to the tolerance.
This gives a finite-dimensional algebra for every
tolerance, and the algebra of a smaller tolerance maps onto the algebra of a
larger one. We study these algebras for all tolerances at once. An algebra has 
no homology by itself. So we choose two modules that
are defined over all of these algebras and take their $\Tor$ groups. In each
degree they form a persistence module indexed by the tolerance, which we
call the \emph{persistent $\Tor$ of the quiver} with its data. Our invariant
is its barcode. Figure~\ref{fig:overview} shows a toy example in which
bars of two kinds occur.

At a fixed tolerance, these groups are well understood. The algebra is the
category algebra of a finite category whose morphisms are the classes of
paths. With constant coefficients its $\Tor$ groups are the homology of the
classifying space of this category, by a formula of Quillen~\cite{Q}. With
coefficients in simple modules their dimensions are the Betti numbers of the
algebra. Webb~\cite{W} extended Gruenberg's resolution from groups to
categories. His results describe these groups in two ways. The first is an
exact sequence in degrees $1$ and $2$, in terms of the commutativity
relations between paths and the cycles of the underlying graph that they
fill. We recall it in Theorem~\ref{thm:exact}. The second consists of
formulas in all degrees, as quotients of intersections of ideals of the
path algebra~\cite[Theorem 2.3 and Corollary 2.4]{W}. For quotients of path
algebras see also Ivanov and Mukoseev~\cite{IM}. The classifying space of a
bound quiver is due to Bustamante~\cite[Section 2]{B}. For a large
tolerance all parallel paths are equal, and the algebra is the commuting
algebra of Green and Schroll~\cite{GS}. It is the incidence algebra of the
reachability poset, which Caputi and Riihim\"aki~\cite{CR} study in
connection with persistence.

Families of this kind have been considered for one choice of the numbers:
the larger of the lengths of the two paths. At the tolerance $r$ its
relations identify all parallel paths with at most $r$ arrows. With these
relations Di, Ivanov, Mukoseev and Zhang~\cite[Proposition 2.2]{DIMZ}
present the $l$-fundamental groupoid of a directed graph, and Kishimoto and
Tong~\cite[Definition 2.10 and Proposition 2.12]{KT} use the same
presentation and relate the abelianizations of its vertex groups to the
magnitude-path spectral sequence~\cite[Theorem 1.1]{KT}. So for this
choice the groupoid obtained from our category by inverting all morphisms is
the groupoid of these papers.
These papers do not consider other numbers
or the $\Tor$ groups in degrees at least $2$. A different family is used by
Melodia~\cite{M}, \cite{SuwayyidWei2025}, Kuribayashi~\cite{K} and Asao~\cite{A}: one nerve,
filtered by the total length of a tuple. There the maps between the levels
are inclusions, and the invariant is stable by the usual argument for
sublevel sets~\cite[Theorem 6.4]{M}. Kuribayashi proves an interleaving of
the nerves of homotopy equivalent enriched
categories~\cite[Theorem 3.9]{K}. In our
family the maps between the levels identify simplices of the nerve and are
not inclusions. Ghrist and Ding~\cite{GD} study network sheaves over a
discrete valuation ring, with the precision as parameter. For a cycle graph
and a sheaf of rank one they find a single bar in the first cohomology,
which ends at the valuation of $h-1$, where $h$ is the
holonomy~\cite[Theorem 5.5(iii)]{GD}. It corresponds to our bars of degree $1$.
What is missing is the dependence on the tolerance for numbers that come
from data.

For commutative rings, $\Tor$ groups along a filtration are used by Liu  et al. ~\cite{liu2023persistent} under the name persistent Tor-algebra. For a filtration 
of a simplicial complex they take the $\Tor$ groups of the face rings over the
polynomial ring and follow them along the
filtration~\cite{liu2023persistent}, and they use the bars as features of
protein complexes. The face rings are quotients of the polynomial ring by
ideals generated by monomials. Our relations are differences of two paths, whereas 
Liu et al. keep the ring fixed, and the module changes along the
filtration. In our setting, the algebra changes with the tolerance, and the
modules are fixed. If we kept the path algebra fixed in the same way, the
$\Tor$ groups would be zero in degrees at least $2$, because the path
algebra is hereditary. The $\Tor$ groups that we use are taken over the
quotient algebras. They are in general not zero in degree $2$ and above,
and in degree $2$ they record the relations that do not follow from
relations between shorter paths.

Our results are the following. First, the barcodes are stable. If each of the
numbers of the input changes by at most a given amount, then the barcode
changes by at most this amount in the bottleneck distance. This holds in
every degree and for all coefficients (Proposition~\ref{prop:stability}).
For matrices the amount is bounded in terms of the change of the matrices
(Corollary~\ref{cor:stabmatrices}). At a single tolerance the algebra itself
does not change, provided that none of the numbers of the input is close to
this tolerance. Second, the barcode is not a function of
the numbers of classes of paths. These numbers are obtained by clustering
the paths and need no algebra, and they determine the alternating sums of
the dimensions of the $\Tor$ groups (Proposition~\ref{prop:euler}). But there
are three representations of $1\rightrightarrows 2\rightrightarrows 3$ with
the same numbers of classes between any two vertices at every tolerance and
with different barcodes (Section~\ref{ss:examples} and
Figure~\ref{fig:counts}). Third, in the degrees $1$ and $2$ the bars can be
read in terms of paths. In degree $1$ with constant coefficients the bars
are the cycles of the underlying graph formed by two parallel paths, and
each bar ends at the tolerance at which the two paths agree
(Proposition~\ref{prop:degree1}). In degree $2$ with coefficients in simple
modules the bars are the commutativity relations that do not follow from
relations between shorter paths (Corollary~\ref{cor:betti}). The statement
in degree $1$ follows from Webb's exact sequence, and the statement in
degree $2$ from the change of rings for a quotient of a hereditary algebra
(Proposition~\ref{prop:coefficients}). For the degrees above $2$ we have
no such description. We also say what the invariant
forgets (Section~\ref{ss:forgets}).

In Section~\ref{sec:example}, we work out one example in full. The quiver
has the vertices $0,\dots,6$ and two arrows from each vertex to the next, so
a path is a word in two letters. The arrows carry two matrices, one for each letter. 
The two matrices satisfy identities between words, and the invariant finds the identities
that do not follow from identities between shorter words. For words of
length at most six, there are five of them. For a copy of the two matrices
with small errors, each of the five gives a long bar of degree $2$, and in a
range of tolerances the copy has exactly the identities of the first two. The example comes from quantum computing: the two matrices are gates on one qubit, a word is a circuit, and
experiments determine the matrices only up to a change of basis, on which
the distance between two matrices depends. So we also define
the input from the measured numbers alone, with a source and a sink added
to the quiver. For each identity, this gives the largest difference between
the numbers of two paths from the source to the sink that contain its two
sides. This number does not depend on the basis, and it is stable under
errors of the measured numbers. The result is less than the model of the whole
device that gate set tomography~\cite{NGR} fits to such data, but it needs
no model and no choice of a basis.

In Section~\ref{sec:setting} we define the algebras and the invariant, and
show that every finite chain of algebras of this kind arises from a
representation. In Section~\ref{sec:first} we compare the barcode with the
numbers of classes of paths, prove the stability, and say what the invariant
forgets. In Section~\ref{sec:exact} we treat the degrees $1$ and $2$. In
Section~\ref{sec:example} we work out the example. Its
computations and proofs are in the appendix. In concluding remarks, we outline 
practical  applications to freight transport,  materials synthesis, and quantum simulation, 
indicating the potential for logistics.

\section{The algebras \texorpdfstring{$A_\eps$}{A_eps}}\label{sec:setting}

Our goal in this section is to define the algebras $A_\eps$ and the
persistence modules that we study. We first fix the conventions on quivers
and say what the input is. We then define $A_\eps$, show that every finite
chain of quotients of this kind occurs for some representation, and define
the invariant.

\subsection{Quivers, paths and the input}\label{ss:input}

A quiver $Q=(Q_0,Q_1,s,t)$ consists of a set $Q_0$ of vertices, a set $Q_1$
of arrows, and maps $s,t\colon Q_1\to Q_0$ that give the source and the
target of an arrow. A path $p=a_1a_2\cdots a_m$ is a sequence of arrows with
$t(a_i)=s(a_{i+1})$. We write paths in the order in which they are travelled,
so $s(p)=s(a_1)$ and $t(p)=t(a_m)$. The length of $p$ is $\lvert
p\rvert=m$. For a vertex $z$ we write $e_z$ for the path of length $0$ at $z$. If
$t(p)=s(q)$, then $pq$ denotes $p$ followed by $q$. Two paths are
\emph{parallel} if they have the same source and the same target. The free
category $\Free(Q)$ has the vertices as objects and the paths from $u$ to $z$
as morphisms from $u$ to $z$.

Throughout the paper, $Q$ is a finite quiver with no oriented cycle. Then $Q$
has finitely many paths, and we write $L$ for the length of the longest path.

Let $k$ be a commutative ring. The path algebra $kQ$ is the free $k$-module
on the set of paths, with the product $p\cdot q=pq$ if $t(p)=s(q)$ and
$p\cdot q=0$ otherwise. A right $kQ$-module $M$ is a covariant
representation: it consists of the $k$-modules $M(z)=Me_z$ and of a map
$M(u)\to M(z)$ for each path from $u$ to $z$. A left module is a
contravariant representation.

The input of our construction is a finite acyclic quiver $Q$ together with a
function
\[
d\colon\{(p,q):\ p,\ q\ \text{parallel paths of }Q\}\longrightarrow[0,\infty).
\]
We assume that $d(p,q)=d(q,p)$ and $d(p,p)=0$, and nothing else. A function $X\times X\to[0,\infty)$ with these two properties is called a
dissimilarity on the set $X$ (Deza and Deza~\cite[Section 1.1]{DD}). So $d$ is
a dissimilarity on each set of parallel paths.
In particular $d$ need not be a metric on the set of paths from $u$ to
$z$.
\begin{itemize}
\item The triangle inequality is not assumed.
\item Distinct paths may have $d(p,q)=0$.
\item No relation between $d(p,q)$ and $d(xpy,xqy)$ is assumed.
\end{itemize}
Two examples of such functions are the following.

\begin{example}\label{ex:inputs}
\begin{enumerate}[label=(\alph*)]
\item\label{it:matrices} \emph{Matrices.} Let $V$ be a representation of $Q$
on finite-dimensional real or complex inner product spaces. So $V$ consists
of a space $V_z$ for each vertex $z$ and a linear map $V_a\colon
V_{s(a)}\to V_{t(a)}$ for each arrow $a$. For a path $p$ let $V_p$ be the
composite along $p$. Put
$d_V(p,q)=\lVert V_p-V_q\rVert$ for a fixed norm on matrices. Unless we say
otherwise, this is the Frobenius norm.
\item\label{it:pm} \emph{Persistence modules.} Suppose that the $V_z$ are
persistence modules indexed by $[0,\infty)$ and that the $V_a$ are morphisms
of persistence modules. We say that a shift $\delta\ge 0$ \emph{kills} a
morphism $f\colon V_u\to V_z$ if the composite of $f$ with the structure
maps $V_z(t)\to V_z(t+\delta)$ is zero for all $t$. Suppose that for all
parallel paths $p$, $q$ some shift kills $V_p-V_q$. This holds, for example,
if every $V_z$ is a finite direct sum of interval modules of finite length.
Then we let $d(p,q)$ be the infimum of the shifts that kill $V_p-V_q$.
\end{enumerate}
\end{example}

In these examples $d$ satisfies more than we assume. In
Example~\ref{ex:inputs}\ref{it:matrices} it is a pseudometric on each set of parallel paths: the
triangle inequality holds, and $d_V(p,q)=0$ if and only if $V_p=V_q$. In
\ref{it:pm} it satisfies the strong triangle inequality
$d(p,q')\le\max(d(p,q),d(q,q'))$, because a
shift that kills two morphisms kills their sum, and a larger shift kills
what a smaller one kills. There $d(xpy,xqy)\le d(p,q)$ holds as well,
because morphisms of persistence modules commute with the structure maps.
The general statements do not use these properties. The definitions use only
the sets of pairs with $d(p,q)\le\eps$, and the stability statements use only
the largest difference $\lvert d-\td\rvert$ between two functions. All
statements of this paper outside
Corollary~\ref{cor:stabmatrices}, Section~\ref{sec:example} and the
numerical examples use only the function $d$.

\subsection{The congruence and the algebra}\label{ss:algebra}

Suppose that $V$ is a representation as in
Example~\ref{ex:inputs}\ref{it:matrices}, and let $p$, $q$ be two paths from
$u$ to $z$. They are two ways of transporting a vector from $V_u$ to $V_z$.
If $V_p=V_q$, the two ways agree, and $V$ is a module over the quotient of
$kQ$ by the relation $p=q$. For maps that come from data the equation
$V_p=V_q$ rarely holds, and the natural question is at which tolerance it
holds. We therefore impose $p=q$ for all pairs with $d(p,q)\le\eps$ and let
$\eps$ vary. The relation ``$d(p,q)\le\eps$'' is in general not transitive, also when $d$
is a metric, and it is not preserved when $p$ and $q$ are extended by the same path at
their ends. An ideal of $kQ$ does not see the difference, so we work with the
equivalence relation that the pairs generate. This leads to the following
definition.

\begin{definition}\label{def:Aeps}
A \emph{congruence} on $\Free(Q)$ is an equivalence relation $\sim$ on the
set of paths with the following two properties.
\begin{enumerate}[label=(\roman*)]
\item Equivalent paths are parallel.
\item If $p\sim q$, then $xpy\sim xqy$ for all paths $x$, $y$ with
$t(x)=s(p)$ and $s(y)=t(p)$.
\end{enumerate}
For $\eps\ge 0$ we let $\sim_\eps$ be the smallest congruence that contains
all pairs of parallel paths with $d(p,q)\le\eps$. We say that $p$ and $q$
\emph{agree at the tolerance $\eps$} if $p\sim_\eps q$. As usual for
quivers with relations, a difference $p-q$ of two parallel paths is called a
\emph{commutativity relation}~\cite[Section I.2.1]{AC}. There the two paths
have length at least $2$.

From $\sim_\eps$ we form three objects.
\begin{itemize}
\item The category $C_\eps=\Free(Q)/{\sim_\eps}$. Its objects are the
vertices, and its morphisms are the classes $[p]$ of paths.
\item The two-sided ideal $I_\eps\subset kQ$ generated by the differences
$p-q$ with $d(p,q)\le\eps$.
\item The algebra $A_\eps=kQ/I_\eps$.
\end{itemize}
\end{definition}

More concretely, $p\sim_\eps q$ if and only if $q$ is obtained from $p$ in
finitely many steps. Each step replaces a subpath by a parallel path at
distance at most $\eps$ from it. We call the passage from $p\sim q$ to
$xpy\sim xqy$ \emph{whiskering}, as is usual for categories.

\begin{proposition}\label{prop:categoryalgebra}
The ideal $I_\eps$ is spanned over $k$ by the differences $p-q$ with
$p\sim_\eps q$. Hence the classes of paths form a $k$-basis of $A_\eps$, and
$A_\eps$ is the category algebra $k[C_\eps]$.
\end{proposition}

\begin{proof}
The span $J$ of these differences is a two-sided ideal that contains the
generators of $I_\eps$, so $I_\eps\subseteq J$. Conversely, the set of pairs
$(p,q)$ of parallel paths with $p-q\in I_\eps$ is a congruence that contains
the generating pairs, so $J\subseteq I_\eps$.
\end{proof}

So the dimension of $e_uA_\eps e_z$ is the number of classes of paths from
$u$ to $z$ at the tolerance $\eps$. Every invariant of the algebra $A_\eps$
is an invariant of the finite category $C_\eps$. We record some direct
consequences.

\begin{remark}\label{rem:basic}
\begin{enumerate}[label=(\roman*)]
\item For $\eps\le\eps'$ we have ${\sim_\eps}\subseteq{\sim_{\eps'}}$, so
there are surjections $A_\eps\to A_{\eps'}$. The congruence $\sim_\eps$
changes only at the finitely many values of $d$.
\item\label{it:endpoint} If $\eps$ is at least the largest value of $d$, all
parallel paths agree. We write $A_\infty$ for this algebra. It is the
incidence algebra of the \emph{reachability poset} of $Q$, in which $u\le z$
if there is a path from $u$ to $z$. 
\item\label{it:radical} A path of length $0$ is parallel to no other path.
Hence $A_\eps=S\oplus\mathfrak r_\eps$, where $S$ is the span of the $e_z$
and $\mathfrak r_\eps$ is the span of the classes of the paths of length at
least $1$. The ideal $\mathfrak r_\eps$ is nilpotent, so it is the radical
of $A_\eps$ when $k$ is a field, and $A_\eps$ is basic.
\item The ideal $I_\eps$ need not be admissible: an arrow can agree with a
parallel arrow or with a longer path. Only relations of the form $p=q$ are
imposed. In Example~\ref{ex:inputs}\ref{it:matrices} the representation $V$
is a module over $A_0$. A relation such as $V_p=0$, or a linear relation
among three paths, is not imposed. So $A_0$ is in general larger than $kQ$
modulo the annihilator of $V$.
\end{enumerate}
\end{remark}

\begin{remark}\label{rem:singlelinkage}
In Example~\ref{ex:inputs}\ref{it:matrices} suppose that every $V_a$ has
operator norm at most $1$, and that the norm satisfies $\lVert
AXB\rVert\le\lVert A\rVert_{\mathrm{op}}\lVert X\rVert\lVert
B\rVert_{\mathrm{op}}$. The Frobenius norm and the operator norm have this
property. Then $d_V(xpy,xqy)\le d_V(p,q)$. So the equivalence relation
generated by the pairs with $d_V\le\eps$ is already a congruence. In this
case the classes of
$\sim_\eps$ between two vertices are the clusters of the matrices $V_p$ under
single-linkage clustering at the scale $\eps$. Without a bound on the norms,
whiskering can identify paths whose matrices are far apart.
\end{remark}

\subsection{Which chains of congruences occur}\label{ss:realization}

One may ask whether the chains $A_0\to A_{\eps_1}\to\cdots$ that come from
the matrices of one representation are special. They are not. To see this we
use the regular representation of a quotient category.

Let $\sim$ be a congruence and $C=\Free(Q)/{\sim}$. The representation
$\Reg(C)$ of $Q$ is defined as follows.
\begin{itemize}
\item The space at a vertex $u$ is the real vector space with basis the set
of morphisms of $C$ with target $u$. The identity of $u$ is one of them. The
inner product is the one for which this basis is orthonormal.
\item An arrow $a\colon u\to w$ acts on the basis by $[g]\mapsto[ga]$.
\end{itemize}
So a path $p$ from $u$ to $z$ acts by $\Reg(C)_p[g]=[gp]$. Let $p$, $q$ be
parallel paths from $u$ to $z$, and let $\nu(p,q)$ be the squared Frobenius
norm of $\Reg(C)_p-\Reg(C)_q$. It is twice the number of morphisms $[g]$
with target $u$ and $[gp]\neq[gq]$. We use three facts about this number.
\begin{enumerate}[label=(\roman*)]
\item If $p\sim q$, then $\nu(p,q)=0$.
\item If $p\not\sim q$, then $\nu(p,q)\ge 2$, because $g=e_u$ is counted.
\item Always $\nu(p,q)\le D^2$, where $D^2$ denotes twice the largest
number of morphisms of $C$ with a common target.
\end{enumerate}

\begin{proposition}\label{prop:realization}
Let ${\sim_0}\subsetneq{\sim_1}\subsetneq\cdots\subsetneq{\sim_r}$ be
congruences on $\Free(Q)$. Then there exist
\begin{itemize}
\item a representation $V$ of $Q$ on real inner product spaces, and
\item numbers $0=\eps_0<\eps_1<\cdots<\eps_r$
\end{itemize}
such that, for every $t$, the congruence $\sim_{\eps_t}$ of $(Q,d_V)$ is
$\sim_t$.
\end{proposition}

\begin{proof}
Let $C_i=\Free(Q)/{\sim_i}$, and let $D_i^2\ge 2$ be the bound of (iii) for
$C_i$. Choose positive integers $m_0,\dots,m_r$ with
$2m_t>\sum_{i<t}m_iD_i^2$ for every $t$. Let $V$ be the direct sum of $m_i$
copies of $\Reg(C_i)$ for $i=0,\dots,r$, and let $d_i$ be the distance for
$\Reg(C_i)$. Then $d_V(p,q)^2=\sum_i m_i\,d_i(p,q)^2$. Put
$\eps_t^2=\sum_{i<t}m_iD_i^2$. Then $0=\eps_0<\eps_1<\cdots<\eps_r$.

Let $p\neq q$ be parallel paths. Let $j$ be the smallest index with
$p\sim_jq$, and put $j=r+1$ if there is none. By (i), (ii) and (iii) we have
$d_i(p,q)=0$ for $i\ge j$ and $2\le d_i(p,q)^2\le D_i^2$ for $i<j$. There
are two cases.
\begin{itemize}
\item If $j\le t$, then $d_V(p,q)^2\le\sum_{i<j}m_iD_i^2\le\eps_t^2$.
\item If $j>t$, then $d_V(p,q)^2\ge 2m_t>\eps_t^2$.
\end{itemize}
So the pairs with $d_V\le\eps_t$ are the pairs of $\sim_t$. Since $\sim_t$
is a congruence, it is the congruence that they generate.
\end{proof}

For $r=0$ this says that every congruence is $\sim_0$ for some
representation. Further congruences can occur between $\eps_t$ and
$\eps_{t+1}$.

\subsection{The invariant}\label{ss:invariant}

From here to the end of the section $k$ is a field. We take $\Tor$ of two
modules that are defined over all $A_\eps$ at once, and we keep the maps
induced by the surjections $A_\eps\to A_{\eps'}$. The modules over
$A_\infty$ have this property, since every $A_\eps$ maps onto $A_\infty$.

A right $A_\infty$-module $M$ is a covariant representation of $Q$ in which
parallel paths act by the same map, that is, a covariant functor from the
reachability poset to vector spaces. A left $A_\infty$-module is a
contravariant functor. Through $A_\eps\to A_\infty$ they are modules over
every $A_\eps$. Two cases are used most.
\begin{itemize}
\item The \emph{constant module} $k$ is $k$ at every vertex, and every path
acts by the identity. It is a right and a left module.
\item The \emph{simple module} $S_u$ is $k$ at the vertex $u$ and $0$ at
the other vertices.
\end{itemize}

\begin{definition}\label{def:invariant}
Let $M$ be a finite-dimensional right $A_\infty$-module and $N$ a
finite-dimensional left $A_\infty$-module, and let $n\ge 0$. For
$\eps\le\eps'$ the surjection $A_\eps\to A_{\eps'}$ induces a map
\[
\Tor_n^{A_\eps}(M,N)\longrightarrow\Tor_n^{A_{\eps'}}(M,N).
\]
These maps compose, so $\eps\mapsto\Tor_n^{A_\eps}(M,N)$ is a persistence
module indexed by $[0,\infty)$. We denote it by $\Tor_n^{A_\bullet}(M,N)$
and call it the \emph{persistent $\Tor$} of $(Q,d)$ in degree $n$ with
coefficients $M$, $N$. Its barcode is the \emph{barcode of $(Q,d)$} in
degree $n$ with these coefficients.
\end{definition}

The spaces $\Tor_n^{A_\eps}(M,N)$ are finite-dimensional, and the module is
constant on each interval between two consecutive values of $d$. So it is a
direct sum of interval modules (see, e.g., \cite{CdSGO}). The barcode is a
finite multiset of intervals $[b,e)$ with $0\le b<e\le\infty$. The
endpoints $b$ and $e$ are $0$, values of $d$, or $\infty$. The bars $[b,\infty)$ are
counted by $\Tor_n^{A_\infty}(M,N)$, which does not depend on $d$.

We compute $\Tor$ by the bar complex over the vertices. Let $A=A_\eps$ and
$A=S\oplus\mathfrak r$ as in Remark~\ref{rem:basic}\ref{it:radical}. It is
well known that $\Tor_n^A(M,N)$ is the homology of the complex
\[
B_n(M,A,N)=M\ot_S\mathfrak r^{\ot_S n}\ot_S N
\]
with the differential $\sum_{i=0}^n(-1)^id_i$. Here $d_0$ lets the first
factor of $\mathfrak r$ act on $M$, and $d_n$ lets the last one act on $N$.
For $0<i<n$ the map $d_i$ multiplies the $i$-th and the $(i+1)$-st factor.
This complex is $M\ot_A\mathcal B\ot_AN$, where $\mathcal B$ is the
projective resolution of the $A$-bimodule $A$ with $\mathcal
B_n=A\ot_S\mathfrak r^{\ot_Sn}\ot_SA$ of Cibils~\cite[Lemma 2.1]{Ci}.

We describe this complex in terms of the category $C=C_\eps$. A basis of
$\mathfrak r^{\ot_S n}$ consists of the sequences
\[
c_0\to c_1\to\cdots\to c_n
\]
of $n$ composable non-identity morphisms of $C$. We refer to the elements
of this basis as \emph{chains}. Then $B_n(M,A,N)=\bigoplus M(c_0)\ot
N(c_n)$, summed over the chains, and the faces act as follows.
\begin{itemize}
\item $d_0$ removes $c_0$ and applies $M$ to $c_0\to c_1$.
\item $d_i$, for $0<i<n$, composes the two morphisms at $c_i$.
\item $d_n$ removes $c_n$ and applies $N$ to $c_{n-1}\to c_n$.
\end{itemize}
A surjection $A_\eps\to A_{\eps'}$ is the identity on $S$ and maps
$\mathfrak r_\eps$ onto $\mathfrak r_{\eps'}$. So it maps chains to chains,
and the induced map of bar complexes gives the maps of
Definition~\ref{def:invariant}.

\begin{example}\label{ex:constant}
For $M=N=k$ the complex $B_\bullet(k,A_\eps,k)$ is the normalized chain
complex of the nerve of the category $C_\eps$. Hence
\[
\Tor_n^{A_\eps}(k,k)=H_n(BC_\eps;k),
\]
the homology of the classifying space $BC_\eps$. This is the case of constant
coefficients of a formula of Quillen~\cite[Section 1, formula (1)]{Q}. We use
the notation $H_n(BC_\eps;k)$ where the nerve is the convenient way to
compute or to picture $\Tor_n^{A_\eps}(k,k)$. The persistence module
$H_n(BC_\bullet;k)$ is not the persistent homology of a filtered space: the
maps $BC_\eps\to BC_{\eps'}$ identify simplices and are not inclusions.
\end{example}

\begin{example}\label{ex:simple}
For $M=S_u$ and $N=S_z$ the complex $B_\bullet(S_u,A_\eps,S_z)$ has as basis
the chains from $u$ to $z$, and its differential consists of the faces
$d_1,\dots,d_{n-1}$ only. We write
\[
\beta_n^\eps(u,z)=\dim\Tor_n^{A_\eps}(S_u,S_z)
\]
and call the collection of these numbers the Betti table of $A_\eps$. The
persistence modules $\Tor_n^{A_\bullet}(S_u,S_z)$ are a persistent version
of it.
\end{example}

\section{First properties}\label{sec:first}

Our goal in this section is to show two properties of the barcode of
$(Q,d)$: it carries more than the numbers of classes of paths, and it is
stable. We also say plainly what it forgets. Throughout, $k$ is a field.

\subsection{What the numbers of classes determine}\label{ss:counts}

The simplest invariant of $A_\eps$ is the matrix $N_\eps$ whose entry
$N_\eps(u,z)$ is the number of morphisms from $u$ to $z$ in $C_\eps$, with
$N_\eps(u,u)=1$. It is the Cartan matrix of $A_\eps$. These numbers are
obtained by clustering the paths and need no algebra. The next statement
says how much of the groups $\Tor$ they determine.

\begin{proposition}\label{prop:euler}
For every $\eps$ and all vertices $u$, $z$,
\[
\sum_n(-1)^n\beta_n^\eps(u,z)=(N_\eps^{-1})(u,z)
\qquad\text{and}\qquad
\sum_n(-1)^n\dim\Tor_n^{A_\eps}(k,k)=\sum_{u,z}(N_\eps^{-1})(u,z).
\]
\end{proposition}

\begin{proof}
The number of chains of $n$ composable non-identity morphisms from $u$ to $z$
is the $(u,z)$ entry of $(N_\eps-1)^n$. These chains form a basis of the
complex $B_\bullet(S_u,A_\eps,S_z)$ of Section~\ref{ss:invariant}, and the
chains between all pairs of vertices form a basis of
$B_\bullet(k,A_\eps,k)$. So the two alternating sums are the $(u,z)$ entry
and the sum of all entries of the matrix $\sum_n(-1)^n(N_\eps-1)^n$. Since
$N_\eps-1$ is nilpotent, this matrix is $N_\eps^{-1}$.
\end{proof}

The matrix $N_\eps$ is the zeta function of $C_\eps$, and $N_\eps^{-1}$ is
its M\"obius function~\cite[Definition 1.1 and Corollary 1.5]{Lei08}. So the
second sum is the Euler characteristic of the finite category $C_\eps$ in
the sense of Leinster~\cite[Definition 2.2]{Lei08}. Since $C_\eps$ is
skeletal and has no endomorphisms except identities, it is also the Euler
characteristic of $BC_\eps$~\cite[Proposition 2.11]{Lei08}.
So the numbers of classes determine the alternating sums, and only the
individual dimensions can carry more.

\subsection{Examples}\label{ss:examples}

\begin{figure}[t]
\centering
\includegraphics{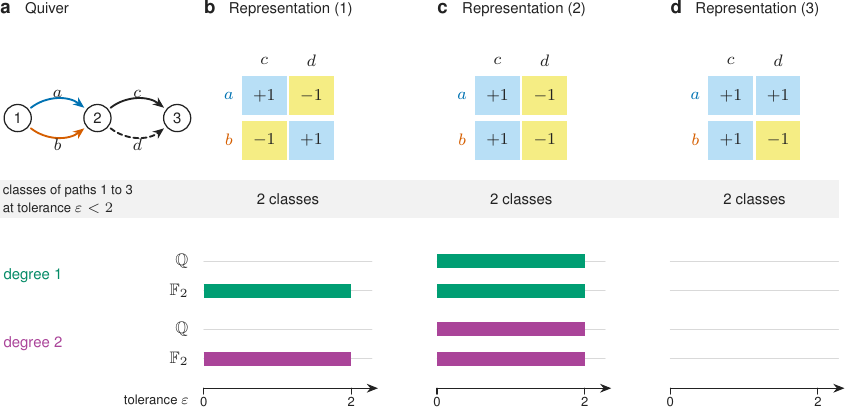}
\caption{Three representations of $1\rightrightarrows 2\rightrightarrows 3$
with the same numbers of classes of paths at every tolerance and with
different barcodes. \textbf{a}, The quiver. \textbf{b}--\textbf{d}, For the
representations (1), (2) and (3) of the text: the number $V_p=\pm 1$ of each
path $p$ from $1$ to $3$, the number of classes of these paths at a
tolerance below $2$, and the bars of degrees $1$ and $2$ with constant
coefficients over $\QQ$ and over $\FF_2$. Every bar is
$[0,2)$.}\label{fig:counts}
\end{figure}

Let $Q$ be the quiver $1\rightrightarrows 2\rightrightarrows 3$ with the
arrows $a,b\colon 1\to 2$ and $c,d\colon 2\to 3$. The paths from $1$ to $3$
are $ac$, $ad$, $bc$, $bd$. We consider three representations, with the
Frobenius norm.
\begin{enumerate}[label=(\arabic*)]
\item $V_a=1$, $V_b=-1$, $V_c=1$, $V_d=-1$ on one-dimensional spaces. Here
$V_{ac}=V_{bd}=1$ and $V_{bc}=V_{ad}=-1$. The integral homology of the nerve
of $C_0$ is $\ZZ/2$ in degree $1$ and $0$ in degree $2$.
\item $V_a=(1,1)^{\mathsf T}$, $V_b=(1,-1)^{\mathsf T}$, $V_c=(1,0)$,
$V_d=(-1,0)$. Here $V_{ac}=V_{bc}=1$ and $V_{ad}=V_{bd}=-1$. The integral
homology is $\ZZ$ in degrees $1$ and $2$.
\item $V_a=(1,1,0)^{\mathsf T}$, $V_b=(1,-1,0)^{\mathsf T}$, $V_c=(1,0,0)$,
$V_d=(0,1,-\sqrt2)$. Here $V_{ac}=V_{bc}=V_{ad}=1$ and $V_{bd}=-1$. The
integral homology is $0$ in degrees $1$ and $2$.
\end{enumerate}
In all three, every distance between two parallel paths is $0$ or $2$, and
at a tolerance below $2$ the four paths from $1$ to $3$ form two classes. So
for every $\eps$ the three representations have the same matrix $N_\eps$.
For $\eps<2$ its entry is $2$ for each of the three pairs of distinct
vertices, and for $\eps\ge 2$ it is the matrix of the chain $1\to 2\to 3$. Their barcodes with constant
coefficients differ (Figure~\ref{fig:counts}).
\begin{itemize}
\item Over $\QQ$, the second representation has the bar $[0,2)$ in degrees
$1$ and $2$. The first and the third have no bars in these degrees.
\item Over $\FF_2$, the first and the second representation have the bar
$[0,2)$ in degrees $1$ and $2$, and the third has none.
\end{itemize}

In the first example the nerve of $C_0$ has the integral homology of the real
projective plane, and the group $\ZZ/2$ is the monodromy of the signs.

\begin{remark}\label{rem:enumeration}
We enumerated all congruences on connected acyclic quivers with at most two
arrows between each ordered pair of vertices, with three vertices ($405$
cases) and with four vertices and at most $9$ paths ($2{,}227$ cases). Up to
relabelling of the vertices, $149$ matrices $N$ occur for more than one
case, and for $7$ of them the integral homology of the nerve takes more than
one value.
\end{remark}

\subsection{Stability}\label{ss:stability}

We first take the function $d$ itself as the input, and we measure a change
of $d$ by the largest change of one of its values. The algebras for two
functions $d$ and $\td$ are quotients of the same algebra $kQ$, and the
identity of $kQ$ compares them. For matrices we then bound the change of
$d_V$ by the change of the matrices (Corollary~\ref{cor:stabmatrices}).

\begin{proposition}\label{prop:stability}
Let $d$ and $\td$ be two functions on the pairs of parallel paths of $Q$ as
in Section~\ref{ss:input}, and let $\gamma\ge 0$ be a number with $\lvert
d(p,q)-\td(p,q)\rvert\le\gamma$ for all parallel paths $p$, $q$. We write $\sim_\eps$, $A_\eps$ for $d$ and
$\approx_\eps$, $\tilde A_\eps$ for $\td$.
\begin{enumerate}[label=(\roman*)]
\item ${\sim_\eps}\subseteq{\approx_{\eps+\gamma}}$ and
${\approx_\eps}\subseteq{\sim_{\eps+\gamma}}$ for all $\eps$.
\item For all $n$, $M$ and $N$ the persistence modules
$\Tor_n^{A_\bullet}(M,N)$ and $\Tor_n^{\tilde A_\bullet}(M,N)$ are
$\gamma$-interleaved. Hence their barcodes are within bottleneck distance
$\gamma$.
\item If no value of $d$ lies in $(s-\gamma,s+\gamma]$, then
$\tilde A_s=A_s$.
\end{enumerate}
\end{proposition}

\begin{proof}
A generating pair of $\sim_\eps$ is a generating pair of
$\approx_{\eps+\gamma}$, which gives (i). So the identity of $kQ$ induces
surjections $A_\eps\to\tilde A_{\eps+\gamma}\to A_{\eps+2\gamma}$ whose
composite is the map of the filtration, and likewise with the roles
exchanged. The induced maps on $\Tor$ form an interleaving, and the bound for
the barcodes follows from the isometry theorem (see, e.g., \cite{CdSGO}). For
(iii), ${\sim_{s-\gamma}}\subseteq{\approx_s}\subseteq{\sim_{s+\gamma}}$, and
the two outer congruences coincide by the assumption.
\end{proof}

\begin{corollary}\label{cor:stabmatrices}
Let $V$ and $V'$ be representations of $Q$ as in
Example~\ref{ex:inputs}\ref{it:matrices}. Suppose that
\begin{itemize}
\item the norm satisfies $\lVert AXB\rVert\le\lVert
A\rVert_{\mathrm{op}}\lVert X\rVert\lVert B\rVert_{\mathrm{op}}$, and
\item $\lVert V_a-V'_a\rVert\le\delta$ for every arrow $a$.
\end{itemize}
Let $M_0$ be the maximum of $1$ and the operator
norms of the arrows of $V$ and $V'$. Then
Proposition~\ref{prop:stability} applies with
$\gamma=2LM_0^{L-1}\delta$. For unitary matrices $\gamma=2L\delta$.
\end{corollary}

\begin{proof}
Writing $V_p-V'_p$ as a telescoping sum over the arrows of $p$ gives $\lVert
V_p-V'_p\rVert\le LM_0^{L-1}\delta$, so $\lvert
d_V-d_{V'}\rvert\le 2LM_0^{L-1}\delta$.
\end{proof}

\subsection{What the invariant forgets}\label{ss:forgets}

The barcode depends on a representation $V$ only through the function $d_V$,
and on $d$ only through the order and the values at which pairs of paths
become identified. We list what is lost.
\begin{itemize}
\item The dimensions of the spaces $V_z$, and the ranks and kernels of the
maps, do not enter. A direct summand of $V$ on which all parallel paths
agree does not change $d_V$ for the Frobenius norm.
\item If $Q$ has no parallel paths, then $A_\eps=kQ$ for every $\eps$. If
$V$ is a commutative diagram, then $d_V=0$ and $A_\eps=A_\infty$ for every
$\eps$. So the barcode has only infinite bars in these cases. In particular
a persistence module indexed by a poset, viewed as a representation of its
Hasse quiver, is not seen.
\item The barcode of a direct sum is not determined by the barcodes of the
summands. Let $Q$ have two vertices and three parallel arrows. For the
one-dimensional representations with the scalars $(0,1,2)$ and $(1,0,2)$ on
the three arrows the bars in degree $1$ are $[0,1)$, $[0,1)$ in both cases.
The direct sum of two copies of the first has the bars $[0,\sqrt2)$,
$[0,\sqrt2)$, and the direct sum of the first and the second has
$[0,\sqrt2)$, $[0,\sqrt5)$.
\item For matrices the function $d_V$ is invariant under unitary changes of
basis at the vertices, and not under general ones. Under all changes of
basis only $A_0$ is invariant. The function of
Example~\ref{ex:inputs}\ref{it:pm} does not have this defect: an isomorphism
of persistence modules commutes with the structure maps, so replacing the
modules at the vertices by isomorphic ones does not change which shifts kill
$V_p-V_q$. For the matrices of Section~\ref{sec:example} we remove the
defect in another way, see Lemma~\ref{lem:ex-numbers}.
\end{itemize}

\section{Degrees one and two}\label{sec:exact}

Our goal in this section is to describe the barcode of $(Q,d)$ in degrees $1$
and $2$. At a fixed tolerance the description is an exact sequence due to
Webb, which we state in terms of paths. From it we read off the bars
of degree $1$. We then give the version with coefficients and the Betti table in degrees at
most $2$.

\subsection{Commutativity relations modulo whiskering}\label{ss:T}

In this subsection $\sim$ is a congruence on $\Free(Q)$,
$C=\Free(Q)/{\sim}$, and $k$ is a commutative ring. We write
$H_n(C;k)=\Tor_n^{kC}(k,k)$, where $kC$ is the category algebra of $C$ and
$k$ is the constant module. By Quillen's
formula~\cite[Section 1, formula (1)]{Q}, $H_n(C;k)$ is the homology
$H_n(BC;k)$ of the classifying space.

For a path $p$ let $\ab(p)\in\ZZ^{Q_1}$ count how often each arrow occurs in
$p$. Let $H_1(Q;k)$ be the kernel of the boundary $k^{Q_1}\to k^{Q_0}$,
$a\mapsto t(a)-s(a)$. It is the first homology of the underlying graph. Two
parallel paths $p$, $q$ form a cycle of this graph: we travel along $p$ and
back along $q$. This is not an oriented cycle of $Q$. Its class is
$\ab(p)-\ab(q)$. If $p\sim q$, the cycle is filled in $BC$. The following
groups keep track of the commutativity relations and of the cycles they fill.

\begin{definition}\label{def:T}
\begin{enumerate}[label=(\roman*)]
\item $D_\sim$ is the group of integer combinations $\sum n_pp$ of paths
such that the coefficients in each class of $\sim$ sum to zero. It is
spanned by the differences $p-q$ with $p\sim q$.
\item $R_\sim\subseteq D_\sim$ is the subgroup spanned by the elements
$(xpy-xqy)-(p-q)$ with $p\sim q$.
\item $T_\sim=D_\sim/R_\sim$, and $\varphi\colon T_\sim\to H_1(Q;\ZZ)$ is
induced by $p-q\mapsto\ab(p)-\ab(q)$.
\end{enumerate}
\end{definition}

So $T_\sim$ consists of the formal differences of agreeing paths, where a
difference and all its whiskerings are the same element. The map $\varphi$
records which cycle of the underlying graph of $Q$ a commutativity relation fills. For $\sim_\eps$ we
write $T_\eps$ and $\varphi_\eps$. The $k$-module
$D_\sim\ot k$ is the ideal $I$ of $kQ$ spanned by the $p-q$ with $p\sim q$, and
$T_\sim\ot k=k\ot_{kQ}I\ot_{kQ}k$.

\begin{theorem}[Webb {\cite[Corollary 2.4 and its proof]{W}}]\label{thm:exact}
For every congruence $\sim$ and every commutative ring $k$ there is an exact
sequence
\[
0\to H_2(C;k)\to T_\sim\ot k\xrightarrow{\ \varphi\ot k\ }H_1(Q;k)\to
H_1(C;k)\to 0,
\]
in which the last map is induced by $\Free(Q)\to C$.
\end{theorem}

The two halves of the sequence are the exact sequence
and the formula for $H_1(C;k)$ that are printed in the proof
of~\cite[Corollary 2.4]{W}. There Webb~\cite[Section 2]{W} takes a free
category $F$ with a finite set of objects, a functor $F\to C$ that is the
identity on objects and surjective on morphisms, and the kernel $N$ of
$kF\to kC$, and ${}^{\bullet}I_F$ and $I_F^{\bullet}$ are the left and the
right augmentation ideal of $kF$. For $F=\Free(Q)$ we have $N=D_\sim\ot k$
and $I_F^{\bullet}\cdot N+N\cdot{}^{\bullet}I_F=R_\sim\ot k$, because
$xny-n=(x-e)ny+n(y-e)$.
The map from $N/(I_F^{\bullet}\cdot N+N\cdot{}^{\bullet}I_F)$ in that proof
is induced by the inclusion $N\subseteq{}^{\bullet}I_F$.
By~\cite[Proposition 2.2]{W} its target
${}^{\bullet}I_F/(I_F^{\bullet}\cdot{}^{\bullet}I_F)$ has the classes of the
elements $e_{t(a)}-a$, for the arrows $a$, as a basis, and we identify it
with $k^{Q_1}$. For a
path $p$ the element $e_{t(p)}-p$ is a sum of multiples of these elements,
one for each arrow of $p$, so its class is $\ab(p)$. Hence the class of
$p-q$ is $\ab(q)-\ab(p)$, and the map is $-\varphi\ot k$. Under the same
identification $(I_F^{\bullet}\cap{}^{\bullet}I_F)/(I_F^{\bullet}\cdot{}^{\bullet}I_F)$
is $H_1(Q;k)$.
For categories with one object the sequence
is older, see Steinberg~\cite{St} and the references there.

\begin{corollary}\label{cor:rank}
\begin{enumerate}[label=(\roman*)]
\item The classes of any set of pairs that generates the congruence $\sim$
generate the group $T_\sim$.
\item We have
\[
\dim H_2(C;\QQ)=\rk T_\sim-\bigl(b_1(Q)-\dim H_1(C;\QQ)\bigr),
\]
where $b_1(Q)=\dim H_1(Q;\QQ)$.
\item Every set of pairs that generates $\sim$ has at
least $b_1(Q)-\dim H_1(C;\QQ)+\dim H_2(C;\QQ)$ elements.
\end{enumerate}
\end{corollary}

\begin{proof}
If the pairs $(p_i,q_i)$ generate $\sim$ and $p\sim q$, then $p$ and $q$ are
joined by a sequence of paths in which each step replaces a subpath $p_i$ by
$q_i$ or $q_i$ by $p_i$. So $p-q$ is a sum of elements
$\pm(xp_iy-xq_iy)$, each of which equals $\pm(p_i-q_i)$ in $T_\sim$. This
gives (i). The formula in (ii) is the exactness of the sequence over $\QQ$,
and (iii) follows from (i) and (ii).
\end{proof}

Corollary~\ref{cor:rank} says that the classes of degree $2$ are the
commutativity relations in excess of the cycles that they fill.

\subsection{The bars of degree one}\label{ss:degree1}

We return to a finite acyclic quiver $Q$ with a function $d$ and a field
$k$. In degree $1$ the barcode of $(Q,d)$ with constant coefficients is
determined by linear algebra on the cycle space of $Q$.

\begin{proposition}\label{prop:degree1}
For $\eps\ge 0$ let $W_\eps\subseteq H_1(Q;k)$ be the span of the vectors
$\ab(p)-\ab(q)$ over the pairs of parallel paths with $d(p,q)\le\eps$.
\begin{enumerate}[label=(\roman*)]
\item $\Tor_1^{A_\eps}(k,k)=H_1(Q;k)/W_\eps$, and every map of the
persistence module $\Tor_1^{A_\bullet}(k,k)$ is onto.
\item All bars of degree $1$ are of the form $[0,e)$. Their number is
$b_1(Q)-\dim W_0$, and the number of bars $[0,\infty)$ is $b_1(Q)-\dim
W_\infty$.
\item The finite ends are obtained as follows. Go through the pairs of
parallel paths in the order of increasing $d$, and keep a pair if its vector
$\ab(p)-\ab(q)$ is linearly independent of the vectors of the pairs kept
before. The values $d(p,q)>0$ of the kept pairs are the ends of the finite
bars.
\end{enumerate}
\end{proposition}

\begin{proof}
By Theorem~\ref{thm:exact}, $\Tor_1^{A_\eps}(k,k)$ is the cokernel of
$\varphi_\eps\ot k$. By Corollary~\ref{cor:rank} the group $T_\eps$ is
generated by the pairs with $d(p,q)\le\eps$, so the image of
$\varphi_\eps\ot k$ is $W_\eps$. The maps of the persistence module are the
quotient maps $H_1(Q;k)/W_\eps\to H_1(Q;k)/W_{\eps'}$, because the last map
of the sequence is induced by $\Free(Q)\to C_\eps$, and the functor
$\Free(Q)\to C_{\eps'}$ is the composite of this functor with
$C_\eps\to C_{\eps'}$.
 A persistence module all of whose maps are onto has only bars
$[0,e)$, and the number of bars with $e>\eps$ is the dimension at $\eps$.
The procedure of (iii) computes the values at which $\dim W_\eps$ increases,
with multiplicity.
\end{proof}

So a finite bar $[0,e)$ in degree $1$ is a cycle formed by two parallel paths
that first agree at the tolerance $e$, directly or through other
commutativity relations. The bar measures by how much the transport along
the two paths differs. The
ends of the bars are the weights of a minimum-weight basis of the space
spanned by the cycles $\ab(p)-\ab(q)$, for the weights $d(p,q)$. Two points
have to be kept in mind when reading these bars.
\begin{itemize}
\item A bar $[0,\infty)$ is a cycle of the underlying graph of $Q$ that is not a combination of
cycles formed by parallel paths. It does not depend on $d$.
\item A cycle also ends when its two paths agree only after a later arrow.
Let $Q$ have the arrows $a,b\colon 0\to 1$ and $c\colon 1\to 2$, with
$d(a,b)=2$ and $d(ac,bc)=0.1$. The bar is $[0,0.1)$.
\end{itemize}
In the last example the difference between $a$ and $b$ is still there for
$0.1\le\eps<2$, and it is hidden by $c$. This is what degree $2$ with simple
coefficients records, see Example~\ref{ex:hidden}.

\subsection{Coefficients}\label{ss:coefficients}

The exact sequence has a version for all coefficients, which is the usual
change of rings for a quotient of a hereditary algebra. We state it for an
arbitrary ideal, since the proof of Corollary~\ref{cor:betti} uses it for
the ideal spanned by the paths of length at least $1$, which is not spanned
by differences of paths.

\begin{proposition}\label{prop:coefficients}
Let $k$ be a field, $I\subseteq kQ$ a two-sided ideal and $A=kQ/I$. For a
right $A$-module $M$ and a left $A$-module $N$ there is an exact sequence
\[
0\to\Tor_2^A(M,N)\to M\ot_{kQ}I\ot_{kQ}N\to\Tor_1^{kQ}(M,N)\to
\Tor_1^A(M,N)\to 0.
\]
For $n\ge 3$ there are isomorphisms
$\Tor_n^A(M,N)\cong\Tor_{n-2}^A(M,I\ot_{kQ}N)$. The sequence and the
isomorphisms are natural in the ideal $I$.
\end{proposition}

\begin{proof}
Let $0\to P_1\to P_0\to N\to 0$ be a projective resolution of $N$ over the
hereditary algebra $kQ$. The complex $A\ot_{kQ}P_1\to A\ot_{kQ}P_0$ consists
of projective $A$-modules. Its homology is $A\ot_{kQ}N=N$ in degree $0$ and
$\Tor_1^{kQ}(A,N)$ in degree $1$. From $0\to I\to kQ\to A\to 0$ and $IN=0$
we get $\Tor_1^{kQ}(A,N)=I\ot_{kQ}N$. So there is an exact sequence
\[
0\to I\ot_{kQ}N\to A\ot_{kQ}P_1\to A\ot_{kQ}P_0\to N\to 0
\]
of $A$-modules whose middle terms are projective. Let $Z$ be the image of
the middle map. This gives two short exact sequences,
\[
0\to I\ot_{kQ}N\to A\ot_{kQ}P_1\to Z\to 0
\quad\text{and}\quad
0\to Z\to A\ot_{kQ}P_0\to N\to 0.
\]
We apply $M\ot_A-$ to both. We have $M\ot_A(A\ot_{kQ}P_i)=M\ot_{kQ}P_i$, and
$M\ot_A(I\ot_{kQ}N)=M\ot_{kQ}I\ot_{kQ}N$ because $MI=0$. Since the modules
$A\ot_{kQ}P_i$ are projective, the two long exact sequences give the
following.
\begin{itemize}
\item $\Tor_n^A(M,N)\cong\Tor_{n-1}^A(M,Z)\cong\Tor_{n-2}^A(M,I\ot_{kQ}N)$
for $n\ge 3$.
\item $\Tor_2^A(M,N)\cong\Tor_1^A(M,Z)$ is the kernel of
$M\ot_{kQ}I\ot_{kQ}N\to M\ot_{kQ}P_1$, and $M\ot_AZ$ is the cokernel of this
map.
\item $\Tor_1^A(M,N)$ is the kernel of $M\ot_AZ\to M\ot_{kQ}P_0$.
\end{itemize}
The kernel of $M\ot_{kQ}P_1\to M\ot_{kQ}P_0$ is
$\Tor_1^{kQ}(M,N)$, and it contains the image of $M\ot_{kQ}I\ot_{kQ}N$. So
$\Tor_1^A(M,N)$ is the quotient of $\Tor_1^{kQ}(M,N)$ by this image. All
maps are induced by the inclusion $I\subseteq kQ$, so they are compatible
with an inclusion of ideals $I\subseteq I'$.
\end{proof}

The sequence and the isomorphisms are also the two-row case of the change
of rings spectral sequence $\Tor_p^A(M,\Tor_q^{kQ}(A,N))\Rightarrow
\Tor_{p+q}^{kQ}(M,N)$~\cite[Theorem 10.73]{Ro}, since
$\Tor_q^{kQ}(A,N)=0$ for $q\ge 2$.

For $M=N=k$ and $I=I_\eps$ we have $k\ot_{kQ}I\ot_{kQ}k=T_\eps\ot k$ and
$\Tor_1^{kQ}(k,k)=H_1(Q;k)$. So we recover Theorem~\ref{thm:exact} over a
field. For simple modules the middle term can be
counted. We fix $\eps$ and write $\sim$ for $\sim_\eps$.

\begin{corollary}\label{cor:betti}
Let $u\neq z$ be vertices. We use the following notation.
\begin{itemize}
\item $\simeq$ is the equivalence relation on the set of paths from $u$ to
$z$ that is generated by the pairs $(xpy,xqy)$ with $p\sim q$ and $x$, $y$
not both of length $0$.
\item For a class $K$ of $\sim$ that consists of paths from $u$ to $z$, the
number $n_K$ is the number of classes of $\simeq$ among the paths of length
at least $2$ in $K$.
\end{itemize}
Then
\[
\beta_1^\eps(u,z)=\#\{K:n_K=0\}\qquad\text{and}\qquad
\beta_2^\eps(u,z)=\sum_K\max(0,n_K-1).
\]
\end{corollary}

\begin{proof}
Let $J\subseteq kQ$ be the ideal spanned by the paths of length at least
$1$. Let $M=S_u$ and $N=S_z$. The middle term of
Proposition~\ref{prop:coefficients} is $e_u\bigl(I/(JI+IJ)\bigr)e_z$. The
space $\Tor_1^{kQ}(S_u,S_z)=e_u(J/J^2)e_z$ has the arrows from $u$ to $z$ as
a basis. By the naturality in the ideal, applied to $I\subseteq J$, the map
between the two is induced by this inclusion. The space $e_uIe_z$ is the
direct sum, over the classes $K$, of the spaces of combinations of the paths
in $K$ with coefficient sum zero. The space $e_u(JI+IJ)e_z$ is spanned by
the differences of two paths in the same class of $\simeq$. An arrow is alone in its class of $\simeq$. So if $K$ contains
$m_K$ arrows, it contributes a space of dimension $m_K+n_K-1$ to the middle
term. Its image in $e_u(J/J^2)e_z$ is spanned by the differences of the
arrows in $K$ and, if $n_K\ge 1$, by the arrows in $K$. So the image has
dimension $m_K-1$ if $n_K=0$ and $m_K$ if $n_K\ge 1$, and the kernel has
dimension $\max(0,n_K-1)$.
\end{proof}

So $\beta_1^\eps(u,z)$ is the number of classes that consist of arrows only.
For $\beta_2^\eps(u,z)$ we count the classes of paths of length at least $2$
in two ways: under the commutativity relations that follow from relations
between shorter paths, and under all relations. The number
$\beta_2^\eps(u,z)$ is the first count minus the second. So in degrees at
most $2$ the Betti table is a comparison of two clusterings of the paths,
and it is computed with two union--find structures. The invariant contains
more than such counts in the maps along $\eps$, in the constant
coefficients, where the cycles of the underlying graph of $Q$ enter, and in
the degrees above $2$.

\begin{example}\label{ex:hidden}
In the second example after Proposition~\ref{prop:degree1}, the paths $ac$
and $bc$ agree from $0.1$ on, and they are in the same class of $\simeq$
from $2$ on, when $a\sim b$. So $\Tor_2^{A_\bullet}(S_0,S_2)$ has the bar
$[0.1,2)$. On this interval the arrow $c$ hides the difference between $a$
and $b$ (Figure~\ref{fig:overview}). The bars of degree $1$ with simple coefficients are $[0,2)$ and
twice $[0,\infty)$.
\end{example}

In degrees above $2$ the groups $\Tor_n^{A_\eps}(k,k)$ need not vanish
(Appendix~\ref{ss:ex-zero}). At a fixed tolerance
Webb~\cite[Theorem 2.3 and Corollary 2.4]{W} gives formulas for them, and we
do not treat their dependence on $\eps$.

\section{A worked example: two quantum gates}\label{sec:example}

Our goal in this section is to test the invariant on one input: a set of
two gates of a quantum computer and a copy of it with errors. We state the
question and the input, list the results, say how to read them, and compare
them with gate set tomography. The
computations and the proofs behind the results are in
Appendix~\ref{app:example}. Throughout the section $k$ is a field and the
norm is the Frobenius norm. All numbers are computed for the stated input
and are not claimed beyond it.

\subsection{The question and the input}\label{ss:ex-input}

\emph{The question.} A \emph{gate} on one qubit is a unitary $2\times 2$
matrix $\mathsf U$. It acts on the real vector space of Hermitian $2\times
2$ matrices by $\rho\mapsto\mathsf U\rho\,\mathsf U^{*}$. In the basis
$\tfrac1{\sqrt2}(1,\sigma_1,\sigma_2,\sigma_3)$ of this space, where the
$\sigma_i$ are the Pauli matrices, this action is $1\oplus R$ for a
rotation $R$ of $\RR^3$. A sequence of gates is a \emph{circuit}. In the
model of gate set tomography~\cite{NGR} a device applies, for each gate,
one real $4\times 4$ matrix that is close to the matrix of the gate and need
not be of the form $1\oplus R$. Experiments estimate numbers $f\,G'_w\,r$
formed with the matrices $G'$ of the device, for a vector $r$ and covectors
$f$. These numbers are probabilities. They do not change when all matrices
are conjugated by one invertible matrix $B$, $r$ is replaced by $Br$ and $f$
by $fB^{-1}$. So experiments determine the matrices of a device at most up
to such a change of basis, which is called the gauge. The question is how
far the device is from the ideal gates, in terms that do not depend on the
basis. By Section~\ref{ss:forgets} the function $d_V$ is invariant under
orthogonal changes of basis only, so for this question the dependence on
the basis is a real defect. We use three inputs.

\begin{figure}[t]
\centering
\includegraphics{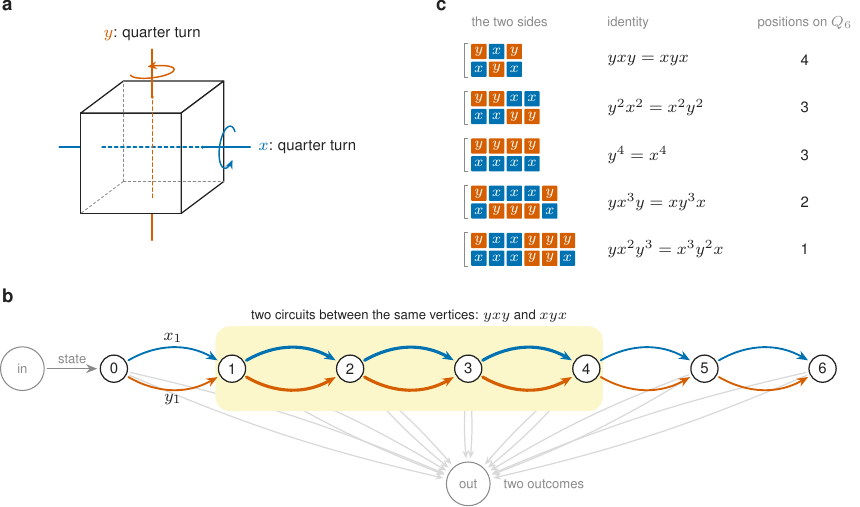}
\caption{The input of the example. \textbf{a}, The gates $x$ and $y$ act on
$\RR^3$ as quarter turns about the first and the second axis. They generate
the group of the $24$ rotations of a cube. \textbf{b}, The quiver $Q_6$ with
the arrows $x_j$ (blue) and $y_j$ (red) in every layer, and in grey the two
further vertices of $\hat Q_6$. The two sides
of $yxy=xyx$, placed between the vertices $1$ and $4$, are parallel paths.
\textbf{c}, The five identities of~\eqref{eq:ex-relations} and the numbers
of their positions on $Q_6$.}\label{fig:gates-setup}
\end{figure}

\emph{The ideal gates.} Let $L\ge 1$. Let $Q_L$ be the quiver with the
vertices $0,1,\dots,L$ and two arrows $x_j,y_j\colon j-1\to j$ for
$j=1,\dots,L$. A path from $u$ to $z$ is a word of length $z-u$ in the
letters $x$, $y$, written in the order travelled. Two words of the same
length that start at the same vertex are parallel. Let
\[
R_x=\begin{pmatrix}1&0&0\\0&0&-1\\0&1&0\end{pmatrix}
\qquad\text{and}\qquad
R_y=\begin{pmatrix}0&0&1\\0&1&0\\-1&0&0\end{pmatrix}
\]
be the rotations of $\RR^3$ by a quarter turn about the first and the second
axis. Let $G_x=1\oplus R_x$ and $G_y=1\oplus R_y$ act on
$\RR^4=\RR\oplus\RR^3$. These are the matrices of the gates
$\exp(-i\pi\sigma_1/4)$ and $\exp(-i\pi\sigma_2/4)$, usually written
$\mathsf X_{\pi/2}$ and $\mathsf Y_{\pi/2}$. The representation $V$ of $Q_L$
has the space $\RR^4$ at every vertex, and $V_{x_j}=G_x$, $V_{y_j}=G_y$ for
all $j$. For a word $w$ we write $G_w=1\oplus R_w$ for the composite, so
$G_{xy}=G_yG_x$. The function of the input is $d_V$ of
Example~\ref{ex:inputs}\ref{it:matrices}. In the computations $L=6$, and
$Q_6$ has $240$ paths of length at least $1$
(Figure~\ref{fig:gates-setup}).

\emph{The changed gates.} Let $\theta=0.05$, let $n_x=\tfrac13(1,2,2)$ and
$n_y=\tfrac13(2,-1,2)$, and let $\Theta_x=1\oplus\exp(\theta K_{n_x})$ and
$\Theta_y=1\oplus\exp(\theta K_{n_y})$. Here $K_nv=n\times v$, so
$\exp(\theta K_n)$ is the rotation by the angle $\theta$ about the unit
vector $n$. The representation $V'$ of $Q_6$ has $V'_{x_j}=\Theta_xG_x$ and
$V'_{y_j}=\Theta_yG_y$. It stands for a device whose two gates are followed
by small fixed rotations.

\emph{The measured numbers.} Let $\hat Q_L$ be the quiver $Q_L$ with two
more vertices, a source $\vin$ and a sink $\vout$, with one arrow $\vin\to
0$ and with two arrows $j\to\vout$ for every $j=0,\dots,L$. Let $r\in\RR^4$
be a vector and $f_0$, $f_1$ covectors. The representation $\hat V$ of
$\hat Q_L$ extends $V$ by the space $\RR$ at $\vin$ and at $\vout$. The
arrow $\vin\to 0$ carries $r$, and the two arrows $j\to\vout$ carry $f_0$
and $f_1$. A path from $\vin$ to $\vout$ is a pair of a word $w$ of length
at most $L$ and of $i\in\{0,1\}$, and it carries the number
\[
\nu_i(w)=f_i\,G_w\,r .
\]
We take $r=\tfrac1{\sqrt2}(1,0,0,1)$, $f_0=\tfrac1{\sqrt2}(1,0,0,1)$ and
$f_1=\tfrac1{\sqrt2}(1,0,0,-1)$. Then $\nu_0(w)+\nu_1(w)=1$. Here $r$ is the
state $\lvert 0\rangle\langle 0\rvert$ and $f_i$ is the functional
$\rho\mapsto\langle i\rvert\rho\lvert i\rangle$. So $\nu_i(w)$ is the
probability of the outcome $i$ when the circuit $w$ is applied to this state
and the result is measured. For $L=6$ there are $127$ circuits. The quiver
$\hat Q_6$ has $1{,}115$ paths of length at least $1$, and $254$ of them go
from $\vin$ to $\vout$. Their numbers are $0$ ($43$ times), $\tfrac12$
($168$ times) and $1$ ($43$ times). For two parallel paths $p$, $q$ of
$\hat Q_L$ we let $d_\nu(p,q)$ be the largest difference
$\lvert\nu(gph)-\nu(gqh)\rvert$ over all ways to complete $p$ and $q$ to
paths from $\vin$ to $\vout$ (Lemma~\ref{lem:ex-numbers}). This function
uses only the numbers that an experiment gives. The changed input $\hat V'$
consists of the matrices of $V'$, of $r'=\tfrac1{\sqrt2}(1,0.01,0,0.98)$, of
$f_0'=\tfrac1{\sqrt2}(0.992,0,0.005,0.98)$ and of $f_1'=f_0+f_1-f_0'$. We
write $\nu'$ for its numbers.

\subsection{Results}\label{ss:ex-results}

\begin{figure}[t]
\centering
\includegraphics{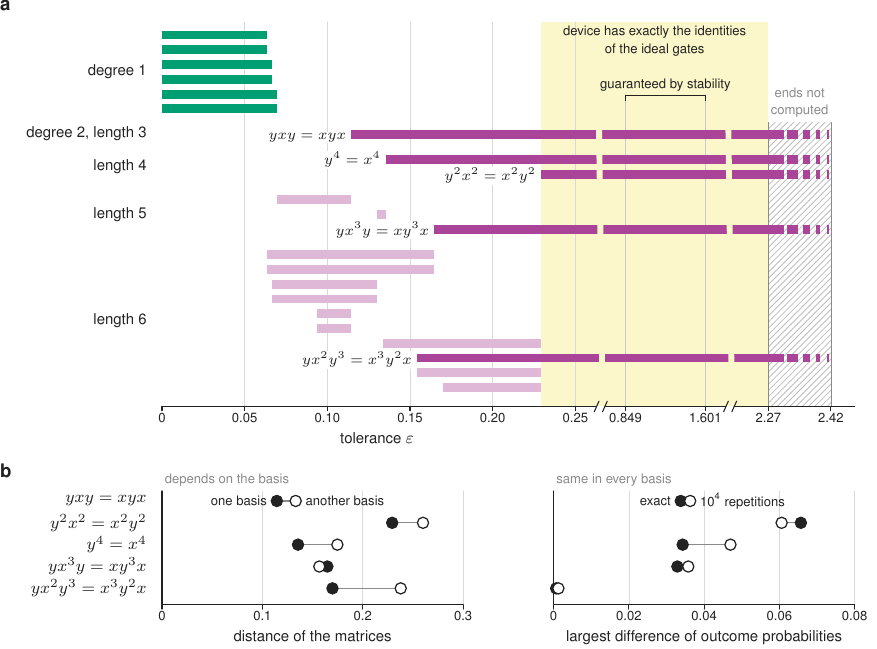}
\caption{Results for the changed gates. \textbf{a}, The barcode of $V'$: the
six bars of degree $1$ with constant coefficients, and the bars of degree
$2$ with simple coefficients of Table~\ref{tab:ex-bars}, by the length
$\ell$ of the paths. Each bar of degree $2$ is drawn once and occurs for the
$7-\ell$ pairs of vertices at the distance $\ell$. The dark bars correspond
to the identities of~\eqref{eq:ex-relations}. Their ends lie between
$2.2711$ and $2.4225$ and were not computed. In the shaded range~\eqref{eq:ex-window} the
classes of paths of $V'$ are those of the ideal gates. The axis is broken
twice, and its three parts have different scales. \textbf{b}, The violation
of each identity (Table~\ref{tab:ex-answer}). Left: the distance of the
matrices of the two sides, in two bases. Right: the largest difference of
outcome probabilities, exact and from $10^4$
repetitions.}\label{fig:gates-results}
\end{figure}

The answer to the question of Section~\ref{ss:ex-input} is in
Table~\ref{tab:ex-answer} and Figure~\ref{fig:gates-results}. In every experiment with at most six gates, the
two sides of each identity of the ideal gates give outcome probabilities
that differ by at most $0.0657$ for the device $\hat V'$. The identity that
is violated most is $y^2x^2=x^2y^2$. These numbers do not depend on the
basis. The distances of the matrices do: the second and the third column
describe the same device in two bases.

\begin{table}[ht]
\centering
\begin{tabular}{lrrrr}
\toprule
 & \multicolumn{2}{c}{matrices, $d_{V'}$} & \multicolumn{2}{c}{numbers,
$d_{\nu'}$}\\
identity & basis of $V'$ & other basis & probabilities & $10^4$ repetitions\\
\midrule
$yxy=xyx$ & $0.1144$ & $0.1332$ & $0.0338$ & $0.0363$\\
$y^2x^2=x^2y^2$ & $0.2293$ & $0.2600$ & $0.0657$ & $0.0606$\\
$y^4=x^4$ & $0.1355$ & $0.1747$ & $0.0343$ & $0.0470$\\
$yx^3y=xy^3x$ & $0.1647$ & $0.1567$ & $0.0329$ & $0.0358$\\
$yx^2y^3=x^3y^2x$ & $0.1698$ & $0.2378$ & $0.0007$ & $0.0013$\\
\bottomrule
\end{tabular}
\caption{The violation of five identities of the ideal gates by the changed
gates. By (R1) below these are the identities between circuits with at
most six gates that do not follow from shorter ones. Columns 2 and 3: the
distance of the matrices of the two sides, for $V'$ and for the same device
in another basis, in which every matrix $M$ is replaced by $BMB^{-1}$ for
the matrix $B$ of Appendix~\ref{ss:ex-numbers}. Columns 4 and 5: the largest difference of
the outcome probabilities of the two sides, over all positions and all
experiments with at most six gates, for the exact probabilities of
$\hat V'$ and for frequencies of $10^4$ repetitions. In the other basis
column 4 is the same.}\label{tab:ex-answer}
\end{table}

\begin{table}[ht]
\centering
\begin{tabular}{lrrrrrr}
\toprule
length $\ell$ & $1$ & $2$ & $3$ & $4$ & $5$ & $6$\\
\midrule
words & $2$ & $4$ & $8$ & $16$ & $32$ & $64$\\
classes at the tolerance $0$ & $2$ & $4$ & $7$ & $10$ & $11$ & $12$\\
$\beta_2^0(u,u+\ell)$ & $0$ & $0$ & $1$ & $2$ & $1$ & $1$\\
\bottomrule
\end{tabular}
\caption{The representation $V$ of $Q_L$ at the tolerance $0$. The numbers
depend only on the length $\ell=z-u$.}\label{tab:ex-zero}
\end{table}

The results in detail are the following.
\begin{enumerate}[label=(R\arabic*)]
\item \emph{The identities of the ideal gates.} Table~\ref{tab:ex-zero}
gives the numbers of classes of paths of $V$ at the tolerance $0$ and the
numbers $\beta_2^0$. Up to the length $8$ exactly five relations between
words do not follow from relations between shorter words:
\begin{equation}\label{eq:ex-relations}
yxy=xyx,\qquad y^2x^2=x^2y^2,\qquad y^4=x^4,\qquad yx^3y=xy^3x,\qquad
yx^2y^3=x^3y^2x .
\end{equation}
On $Q_6$ they can be placed at $4+3+3+2+1=13$ positions. These $13$ pairs
generate the congruence $\sim_0$, and no smaller set of pairs does.
\item \emph{The barcode of the changed gates.}
Figure~\ref{fig:gates-results} shows the bars of
$\Tor_2^{A_\bullet}(S_u,S_{u+\ell})$ for $V'$, and Table~\ref{tab:ex-bars}
in Appendix~\ref{ss:ex-zero} lists them. They depend
only on $\ell$, so each bar in the row $\ell$ occurs for the $7-\ell$ pairs
of vertices at this distance. In all, $V'$ has $26$ bars of degree $2$ with
simple coefficients that start below $1$. Of these, $13$ are long, one for
each relation of~\eqref{eq:ex-relations} and each of its positions. They
start at $0.1144$, $0.2293$, $0.1355$, $0.1647$ and $0.1542$, in the order
of~\eqref{eq:ex-relations}.
\item \emph{The identities are recovered.} The classes of paths of $V'$ at
the tolerance $s$ are the classes of $V$ at the tolerance $0$ exactly for
\begin{equation}\label{eq:ex-window}
s_0\le s<s_1\qquad\text{with }s_0\approx 0.2293\text{ and }s_1\approx 2.2711 .
\end{equation}
The stability results of Section~\ref{ss:stability} guarantee this for
$0.849\le s<1.601$.
\item \emph{Degree $1$.} For $k=\FF_p$ with $p=2^{31}-1$ and for $k=\FF_2$
the changed gates have six bars of degree $1$ with constant coefficients.
They are $[0,e)$ with $e=0.0635$, $0.0635$, $0.0664$, $0.0664$, $0.0694$,
$0.0694$, so all of them end before the first relation
of~\eqref{eq:ex-relations} holds. The ideal gates have no bar of degree
$1$ over these fields. They have $H_1(BC_0;\ZZ)\cong\ZZ/3$, so in
characteristic $3$ there is one bar $[0,\sqrt6)$ for $V$, and one of the six
bars of $V'$ becomes $[0,2.2711)$.
\item \emph{First order.} For $L=6$ we have $\Ext^1_{A_0}(V,V)=0$. The
first-order changes of the twelve matrices of $V$ modulo first-order
changes of the bases at the seven vertices form a space of dimension
$192-110=82$. The first-order violations of the $13$ pairs of (R1), which
are matrices, determine every element of this space. Their norms agree with
the second column of Table~\ref{tab:ex-answer} up to terms of second order
in $\theta$ (Appendix~\ref{ss:ex-first}). For a device with the same change
in every layer and one basis for all vertices, the violations determine
$16$ of the $18$ parameters, or $12$ of $13$ if the trace is preserved. The
missing ones multiply every gate by the same matrix $1+\tau Y$, where $Y$
commutes with both gates. If the trace is preserved there is one of them,
the multiplication of $\RR^3$ by the same factor after every gate. This does
not contradict $\Ext^1_{A_0}(V,V)=0$: such a change is a first-order change
of bases that differs from vertex to vertex
(Remark~\ref{rem:ex-layers}).
\item \emph{The measured numbers.}
\begin{itemize}
\item The function $d_{\nu'}$ does not depend on the basis. The change of
basis $B$ moves the matrices of the device from the distance $0.0707$ to a
distance of up to $1.1004$ from the ideal ones, and it changes the numbers
$\nu'$ by less than $10^{-15}$.
\item For $d_{\nu'}$ we computed the classes and the bars of degree $2$
with simple coefficients at $41$ tolerances up to $0.1313$. There are $413$
bars, and $24$ of them reach the last tolerance. At this tolerance there
are $153$ classes, and they are the classes of the numbers $\nu$ of the
ideal gates at the tolerance $0$. We did not match these bars with
identities one by one; per identity we report the values of $d_{\nu'}$ in
Table~\ref{tab:ex-answer}.
\item With each number replaced by the frequency of $10^4$ repetitions,
which changes the numbers by up to $\eta=0.0144$, the classes at the last
tolerance and the numbers $\beta_2$ there are the same, and the values of
Table~\ref{tab:ex-answer} move by less than $2\eta$.
\item For the same change in every layer, one basis and preserved trace,
the device has $31$ first-order parameters, of which $12$ are changes of
basis and $19$ remain. The differences of numbers that are equal for the
ideal gates determine $18$ of them. The missing one is the contrast of
Proposition~\ref{prop:ex-contrast}.
\end{itemize}
\end{enumerate}

\subsection{How to read the results}\label{ss:ex-reading}

Table~\ref{tab:ex-dictionary} translates the objects of this paper into
statements on the device.

\begin{table}[ht]
\centering
\begin{tabular}{p{0.34\textwidth}p{0.58\textwidth}}
\toprule
in this paper & for the gates\\
\midrule
a path, a word & a circuit\\
two paths agree at the tolerance $\eps$ & the two circuits cannot be told
apart at the precision $\eps$, directly or through other circuits\\
the number of classes & the number of operations that can be told apart\\
a relation counted by $\beta_2^0$ & an identity between circuits of the
ideal gates that does not follow from identities between shorter
circuits\\
$d_{\nu'}(p,q)$ for the two sides of an identity & the largest difference
of outcome probabilities between the two circuits in any experiment that
contains them\\
a bar $[b,\dagger)$ of degree $2$ & such an identity; $b$ is the precision
from which the device has a relation between circuits of this length that
does not follow from shorter ones (up to the length $5$ the identity itself,
for the length $6$ see below)\\
a short bar $[b,e)$ of degree $2$ & an identity between long circuits that
the device satisfies from $b$ on, while the shorter identities behind it
hold only from $e$ on: the errors cancel in part\\
the interval~\eqref{eq:ex-window} & the precisions at which the device has
exactly the identities of the ideal gates\\
a bar $[0,e)$ of degree $1$ & a cycle formed by two circuits; $e$ is the
precision from which the two circuits agree, directly or through other
identities\\
$\Ext^1_{A_0}(V,V)=0$ & the violations of the identities, as matrices,
determine small errors of the gates up to a small change of the basis at
every vertex\\
\bottomrule
\end{tabular}
\caption{How the terms of this paper read for a set of
gates.}\label{tab:ex-dictionary}
\end{table}

\emph{Reading Table~\ref{tab:ex-answer}.} A row says how well the device
satisfies one identity of the ideal gates.
\begin{itemize}
\item The fourth column is the one to use for a device: it is a difference
of probabilities, it can be estimated from measurements (fifth column), and
it is the same in every basis.
\item The fourth column measures errors of the gates only: its entry is
$0$ whenever the matrices of the device satisfy the identity, whatever the
state and the measurement are. The state and the measurement set its scale.
For this device, if $r'$ is replaced by a state with less contrast, in which
the last three coordinates of $r'$ are multiplied by $\lambda$, the whole
column is multiplied by $\lambda$. For comparison, the matrices of the
changed gates are at the distance $0.0707$ from the ideal ones, and the
probabilities $\nu'$ differ from the ideal ones by up to $0.0761$.
\item The last identity has the value $0.0007$ although its matrices differ
by $0.1698$. It fills all six layers, so the only experiments that contain
it are the two circuits themselves, with no gates before or after. For this
state and this measurement the two probabilities nearly coincide. For
$L\ge 7$ more experiments contain this identity; we did not compute them.
\end{itemize}

\emph{Reading the barcode (Figure~\ref{fig:gates-results} and
Table~\ref{tab:ex-bars}).}
\begin{itemize}
\item The bars with an end $\dagger$ are the $13$ long bars of (R2). On
the interval~\eqref{eq:ex-window} they are the only bars, and
their numbers are the numbers $\beta_2^0$ of Table~\ref{tab:ex-zero}. For
$\ell=3$, $4$ and $5$ such a bar starts at the tolerance at which the two
sides $p$, $q$ of its relation agree, which is $d_{V'}(p,q)$, the second
column of Table~\ref{tab:ex-answer}. For $\ell=6$ the class of $V$ that contains the two sides
of $yx^2y^3=x^3y^2x$ consists of the four words $x^3y^2x$, $xy^2x^3$,
$yx^2y^3$ and $y^3x^2y$. The two sides agree from $0.1698$ on. The bar
starts earlier, at $0.1542$: there $x^3y^2x$ agrees with $y^3x^2y$, and
$yx^2y^3$ with $xy^2x^3$, and neither follows from relations between
shorter paths. This is why two bars start at $0.1542$.
\item The other bars are short. Such a bar $[b,e)$ is a relation between
long paths that holds from $b$ on and follows from relations between
shorter paths only from $e$ on. For example $xy^2xy=yxy^2x$ follows from
$yxy=xyx$, applied twice. It holds from $0.0694$ on, and $yxy=xyx$ holds
from $0.1144$ on. This is the bar $[0.0694,0.1144)$, and it is the situation
of Example~\ref{ex:hidden}.
\item The order of the starting points carries information on $V'$ that $V$
does not have: the relation $y^2x^2=x^2y^2$ is the last one to hold, and it
ends three of the short bars for $\ell=6$.
\end{itemize}

\subsection{Comparison with gate set tomography}\label{ss:ex-comparison}

Gate set tomography~\cite{NGR} is a standard method for this kind of data.
It fits a model of the device to the measured frequencies of a designed set
of circuits. The fitted model is determined up to a change of basis, and a
basis is then chosen by an optimization. Columns 2 and 3 of
Table~\ref{tab:ex-answer} show why a choice is needed: an admissible change
of basis moves the distances of the matrices. Quantities that do not depend
on the basis are the subject of~\cite{GOP}. There the first-order changes
modulo changes of basis are computed by linear algebra for general sets of
gates, and it is stated that no good parametrization of sets of gates that
is independent of the basis is known. For the input of this section the
count of~\cite[Figure 8]{GOP} is the one of (R6).
Table~\ref{tab:ex-comparison} puts the two approaches side by side.

\begin{table}[ht]
\centering
\begin{tabular}{p{0.16\textwidth}p{0.36\textwidth}p{0.38\textwidth}}
\toprule
 & gate set tomography & this section, for the numbers $\nu'$\\
\midrule
data & frequencies of a designed set of circuits & frequencies of all
circuits of length at most $L$\\
model & matrices for the gates, the state and the measurement, fitted to
the data & none is fitted; the identities of the ideal gates are used only
to read the result\\
basis & chosen after the fit by an optimization & not needed: $d_\nu$ does
not change under a change of basis\\
output & all matrices; here $31$ parameters, of which $19$ do not depend
on the basis & for each identity, the largest difference of probabilities
(Table~\ref{tab:ex-answer}); the classes of circuits and the bars\\
to first order & the numbers themselves determine all $19$ parameters
(Appendix~\ref{ss:ex-numbers}) & the differences of ideally equal numbers,
from which $d_\nu$ is built, determine $18$ of the $19$; the invariant does
not return these parameters, only sizes of violations\\
errors of the data & enter through the fit, with statistical error bars &
change $d_\nu$ by at most twice the largest error
(Lemma~\ref{lem:ex-numbers})\\
\bottomrule
\end{tabular}
\caption{Gate set tomography and the invariant of this paper for the input
of this section.}\label{tab:ex-comparison}
\end{table}

So the invariant gives less than a fitted model: it gives sizes of
violations of identities and the classes of circuits, and not the matrices
or error rates. What it gives needs no fitted model of the device and no
choice of a basis, it
is stated in terms of identities between circuits, and the effect of
errors of the data is bounded by Proposition~\ref{prop:stability}. The
comparison has the following limits.
\begin{itemize}
\item We did not run gate set tomography on the numbers $\nu'$. So we make
no statement on accuracy or on cost.
\item The example has one qubit and two gates, and its numbers are
computed from a model and not measured. The number of circuits of length
at most $L$ grows like $2^L$, and the classes are computed for all paths.
\item The results (R2), (R3) and (R5) are for the matrices. They depend on
the basis, or hold up to a change of basis at every vertex. For the
measured numbers we report the values of Table~\ref{tab:ex-answer}, the
classes and the numbers of bars, and no reading of the single bars.
\item With one state and one measurement the numbers separate fewer paths
of $\hat Q_6$ than the matrices do, $153$ classes against $194$, and an
identity
can look better than it is, as the last row of Table~\ref{tab:ex-answer}
shows.
\item Only violations that are larger than the errors of the data are
resolved. Gate set tomography uses long circuits that are designed to
amplify small errors~\cite{NGR}; nothing of this kind is used here.
\item The reading needs identities. For two rotations in general position
we found no relation between words of length at most $10$, and then the
relations determine nothing.
\end{itemize}

\section{Conclusion and remarks on applications}\label{sec:conclusion}

In this paper, we attached a barcode to a quiver whose parallel paths agree
only approximately. For every tolerance, we identified the parallel paths
that agree and took the $\Tor$ groups of the resulting algebra. The barcode
is stable, and it is not determined by the numbers of classes of paths. In
degree one, a bar is a cycle formed by two parallel paths, and it ends when
they agree. In degree two, a bar is a relation between two paths that does
not follow from relations between shorter paths. For two quantum gates with
errors, the long bars are the identities of the exact gates. Above degree
two, the bars are a further stable invariant, and their description is
open.

We end with three applications. The method takes two things as input.
\begin{itemize}
\item A direction: the arrows are the steps of a process that does not
return to a vertex.
\item A number for every two parallel paths, that is, for every two ways
from one vertex to another. It says by how much the two ways differ. It
comes from matrices on the arrows
(Example~\ref{ex:inputs}\ref{it:matrices}), from numbers that are measured
for whole paths (Lemma~\ref{lem:ex-numbers}), or from a cost of the paths.
\end{itemize}
In Section~\ref{sec:example}, a rule predicts exact agreement, and the data
follow it only approximately. In the next three settings, a path is a
route, and the routes from a start to a goal differ in time, in cost or in
accuracy. In each setting, the barcode shows what a list of numbers for the
single routes does not.

\begin{figure}[t]
\centering
\includegraphics{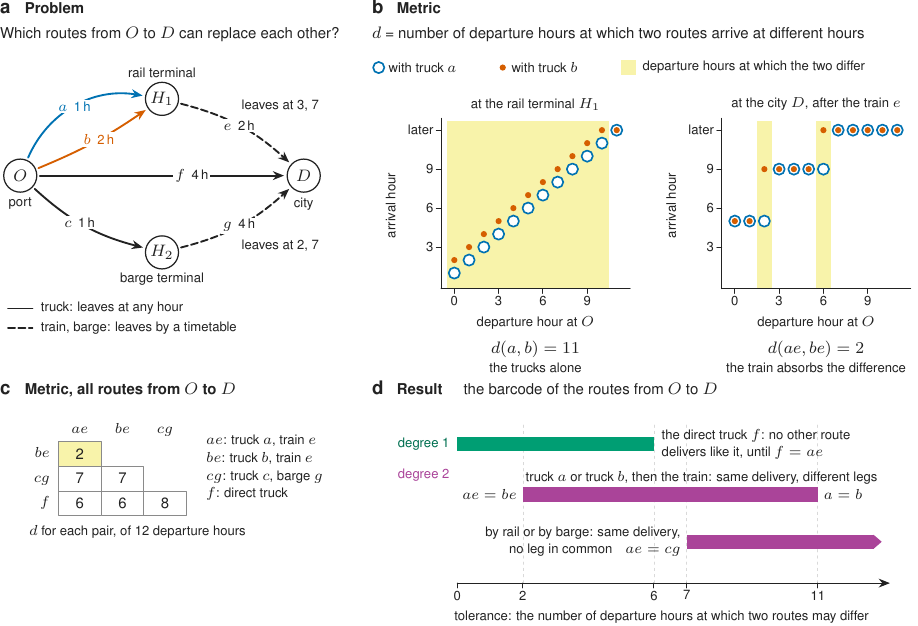}
\caption{Timetables between a port $O$ and a city $D$. \textbf{a}, The legs
with their travel times. The train and the barge leave at the hours shown.
\textbf{b}, The arrival hour for each of the $12$ departure hours of a day,
for the trucks $a$ and $b$ alone and for each of them followed by the train
$e$. ``Later'' means after the last hour of the day. \textbf{c}, The values
of $d$ for the four routes. \textbf{d}, The bars with simple coefficients at
$O$ and $D$. A bar of degree $1$ is a direct leg, and it ends when a longer
route agrees with it. A bar of degree $2$ starts when two routes agree, and
it ends when this follows from an agreement of shorter
routes.}\label{fig:timetable}
\end{figure}

\begin{remark}\label{rem:timetable}
\emph{Timetables in freight transport.} Between a port and a city, goods
travel by truck, train and barge, and a planner asks which routes can
replace each other. A truck leaves at any hour. A train or a barge leaves by
a timetable, so the time on a route depends on the hour of departure, and no
single number describes a route. For two parallel routes $p$ and $q$, let
$d(p,q)$ be the number of departure hours at which they arrive at different
hours. This is half the squared distance of
Example~\ref{ex:inputs}\ref{it:matrices} for the matrices that send a
departure hour to the arrival hour. The barcode shows which routes replace
each other as wholes and not leg by leg (Figure~\ref{fig:timetable}). The
bar of degree $2$ from $2$ to $11$ says that the slow truck replaces the fast
one at $10$ of $12$ departure hours once the train follows, although the
trucks alone differ at $11$ hours: the train absorbs the difference. The
travel times of the two routes, $3$ and $4$ hours, do not show this. If a
change of the timetables changes the arrivals of every route at no more than
$m$ departure hours, then the barcode moves by at most $2m$
(Proposition~\ref{prop:stability}). The bars are features of a transport
network for a machine learning model.

Persistent Tor could support logistics by showing which routes in a directed transport network can replace each other. It also catches cases where a timetable cancels out differences between legs. Its stability under small schedule changes makes it promising for disruption analysis and as a source of features for machine learning, though so far it has only been shown on a toy example.
\end{remark}

\begin{figure}[t]
\centering
\includegraphics{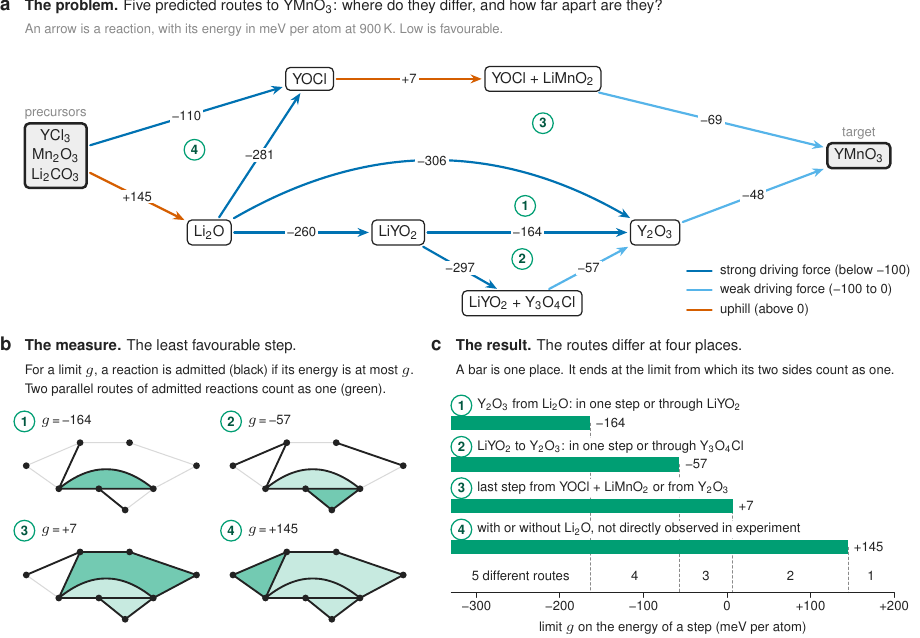}
\caption{The routes to YMnO$_3$ from the reactions that are predicted
in~\cite[Table~1]{MDP}. \textbf{a}, The eleven reactions as a quiver. A
vertex is a set of phases, labelled by the phases formed last. Reactions of
a pathway that do not depend on each other are drawn in one order. The numbers
are the reaction energies of~\cite{MDP}, and the cost of a reaction
increases with its energy. \textbf{b}, The quiver at four limits. Dark green
marks the two routes that agree from this limit on. \textbf{c}, The barcode
of degree~$1$ with constant coefficients, and the number of classes of
routes from the precursors to YMnO$_3$.}\label{fig:reactions}
\end{figure}

\begin{remark}\label{rem:reactions}
\emph{Materials synthesis.} To plan a synthesis, McDermott,
Dwaraknath and Persson~\cite{MDP} build a network of the reactions between
the phases of a chemical system, and they rank the routes from the
precursors to the target by a cost. They note that the ranking ``is very
sensitive to the choice and form of the cost function'', and they leave the
best routes to be inspected by hand~\cite[Discussion]{MDP}. The barcode
organizes these routes. A vertex is a set of phases, an arrow is a reaction,
and for two different parallel routes $p$ and $q$, the number $d(p,q)$ is
the largest cost of a reaction on $p$ or on $q$. In degree~$1$ with constant
coefficients, a bar is a place where two routes differ, and it ends at the
cost from which the two routes agree. The eleven reactions of the five pathways to YMnO$_3$
in~\cite[Table~1]{MDP} form five routes, which differ at four places
(Figure~\ref{fig:reactions}). The longest bar separates the one route that
avoids Li$_2$O from the other four, and Li$_2$O was not directly observed
in the experiment~\cite[Results]{MDP}. An increasing change of the cost function
moves the ends of the bars, and it changes neither their number nor their
places. Further numbers of a reaction, such as its selectivity~\cite{MMR},
give one limit each in place of the weights of a combined cost. The ends of
the bars are features for a model that predicts the outcome of a synthesis.

Persistent Tor has potential in materials synthesis as a tool for planning and comparing synthesis routes. It could flag which processing paths are interchangeable and which depend on a single critical step or intermediate. That would help chemists choose robust routes, plan alternatives when a precursor or step fails, and focus experiments on the reactions that actually set routes apart. Since the results hold up under changes to the cost function, the method could also combine several criteria, such as energy, selectivity, yield, and/or cost, without forcing them into one score.
\end{remark}

\begin{figure}[t]
\centering
\includegraphics{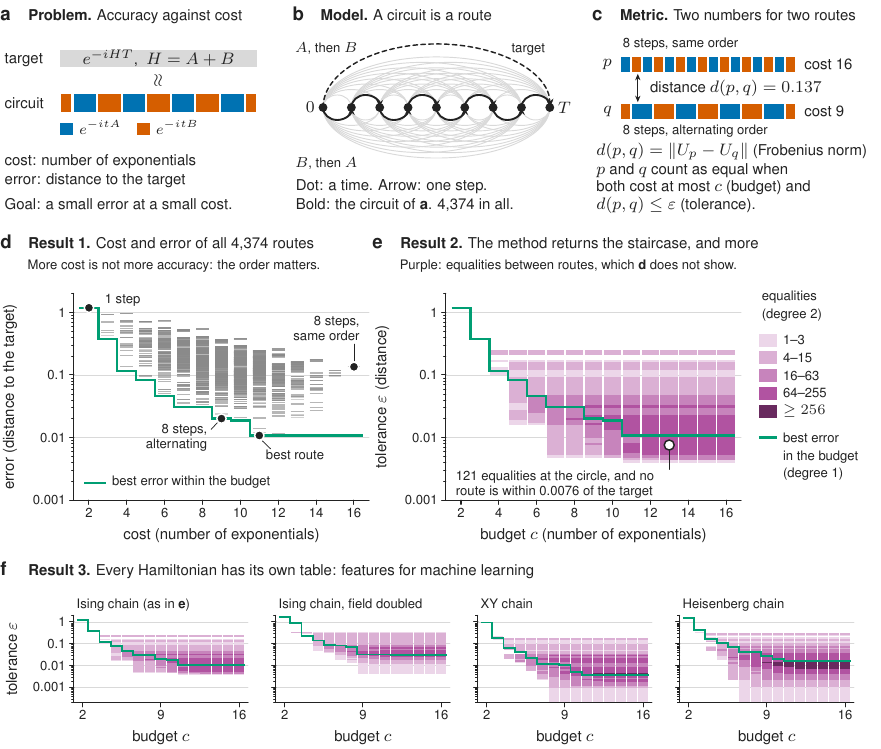}
\caption{Product formulas as routes. The example is the Ising chain
$A=Z_1Z_2+Z_2Z_3$, $B=X_1+X_2+X_3$ on three qubits, with $T=0.5$ and $N=8$
time steps. \textbf{a}--\textbf{c}, The problem, the quiver, and the two
numbers that the method uses. \textbf{d}, Every grey line is one route.
\textbf{e}, The dimensions of $\Tor$ with simple coefficients at $0$ and
$T$. In degree~$1$, the class of $e^{-iHT}$ ends on the staircase. In
degree~$2$, the colour gives the number of relations, that is, of equalities
between routes that do not follow from shorter times. \textbf{f}, The same
for $B$ replaced by $2B$, for $A=X_1X_2+X_2X_3$, $B=Y_1Y_2+Y_2Y_3$, and for
$A=X_1X_2+Y_1Y_2+Z_1Z_2$, $B=X_2X_3+Y_2Y_3+Z_2Z_3$.}\label{fig:trotter}
\end{figure}

\begin{remark}\label{rem:trotter}
\emph{Product formulas in quantum simulation.} To find the eigenvalues of a
Hamiltonian $H=A+B$ by phase estimation, a quantum computer runs circuits
that approximate $e^{-iHT}$ by products of exponentials of $A$ and of
$B$~\cite{YC}. The error is bounded in terms of nested commutators of $A$
and $B$~\cite[Theorem~6]{CSTWZ} and depends on the order of the
exponentials~\cite{TLMWC}, and every exponential costs gates
(Figure~\ref{fig:trotter}a). We read a circuit as a route
(Figure~\ref{fig:trotter}b). The vertices are the times
$0,\Delta,\dots,N\Delta=T$. For $s<t$, two arrows from $s$ to $t$ carry the
two steps of duration $t-s$, first $A$ or first $B$, and one more arrow from
$0$ to $T$ carries $e^{-iHT}$. A path is a circuit, and its cost is its
number of exponentials. For a budget $c$ and a tolerance $\eps$, we identify
two parallel paths if both cost at most $c$ and their unitaries differ by at
most $\eps$ (Figure~\ref{fig:trotter}c). This is the algebra of
Section~\ref{sec:setting} for the function $\max(w/c,d/\eps)$ at the
tolerance $1$, where $w(p,q)$ is the larger of the two costs for $p\neq q$.
The $\Tor$ groups form a persistence module in $c$ and $\eps$, and
Corollary~\ref{cor:betti} gives its dimensions
(Figure~\ref{fig:trotter}e). In degree~$1$, they contain the best accuracy
within every budget. In degree~$2$, they count the relations between
circuits that do not follow from relations over shorter times. Such
relations hold at tolerances at which no circuit agrees with $e^{-iHT}$, and
a list of costs and errors (Figure~\ref{fig:trotter}d) does not contain
them. The module does not depend on a basis and is stable
(Proposition~\ref{prop:stability}), and its dimensions differ between
Hamiltonians (Figure~\ref{fig:trotter}f). So they are features of a
Hamiltonian for models that learn to choose the order of the
exponentials~\cite{ATE}.

Persistent Tor could help evaluate step-by-step computational algorithms such as those in 
quantum computing, linear algebra, machine learning, etc. Beyond each variant's cost, complexity, memory, and error, it shows which variants are equivalent at a given precision request or number of operation constraint. Because the results are stable, they could support fair comparisons and the automatic choice of an algorithm.
\end{remark}

In summary, persistent Tor can be applied in many fields where different paths, routes, plans or procedures need to be compared quantitatively. It shows which alternatives are interchangeable and at what tolerance, giving stable, interpretable insight that rankings of individual options cannot provide.

\section*{Acknowledgment}

This work was supported in part by the University of Georgia and the  Georgia Research Alliance. 

\section*{AI Usage Disclosure}
The authors used Claude (Anthropic) for grammar and \LaTeX{} checking, proofreading,
literature searching, and generating Python code to check the examples.

\bibliographystyle{plain} 
\bibliography{references}

@misc{A,
  author       = {Asao, Y.},
  title        = {Magnitude and magnitude homology of filtered set enriched categories},
  year         = {2023},
  eprint       = {2303.05677},
  archivePrefix = {arXiv},
  primaryClass = {math.AT}
}

@article{liu2023persistent,
  title={Persistent tor-algebra for protein--protein interaction analysis},
  author={Liu, Xiang and Feng, Huitao and L{\"u}, Zhi and Xia, Kelin},
  journal={Briefings in Bioinformatics},
  volume={24},
  number={2},
  pages={bbad046},
  year={2023},
  publisher={Oxford University Press}
}

@book{AC,
  author    = {Assem, I. and Coelho, F. U.},
  title     = {Basic representation theory of algebras},
  series    = {Graduate Texts in Mathematics},
  volume    = {283},
  publisher = {Springer},
  year      = {2020}
}

@article{B,
  author  = {Bustamante, J. C.},
  title   = {The classifying space of a bound quiver},
  journal = {Journal of Algebra},
  volume  = {277},
  year    = {2004},
  pages   = {431--455}
}

@misc{CB,
  author = {Crawley-Boevey, W.},
  title  = {Lectures on representations of quivers},
  note   = {Notes of a course, Oxford},
  year   = {1992}
}

@book{CdSGO,
  author    = {Chazal, F. and de Silva, V. and Glisse, M. and Oudot, S.},
  title     = {The structure and stability of persistence modules},
  publisher = {Springer},
  year      = {2016}
}

@article{Ci,
  author  = {Cibils, C.},
  title   = {Rigidity of truncated quiver algebras},
  journal = {Advances in Mathematics},
  volume  = {79},
  year    = {1990},
  pages   = {18--42}
}

@article{CR,
  author  = {Caputi, L. and Riihim{\"a}ki, H.},
  title   = {On reachability categories, persistence, and commuting algebras of quivers},
  journal = {Theory and Applications of Categories},
  volume  = {41},
  number  = {12},
  year    = {2024},
  pages   = {426--448}
}

@book{DD,
  author    = {Deza, M. M. and Deza, E.},
  title     = {Encyclopedia of distances},
  edition   = {2nd},
  publisher = {Springer},
  year      = {2013}
}

@article{DIMZ,
  author  = {Di, S. and Ivanov, S. O. and Mukoseev, L. and Zhang, M.},
  title   = {On the path homology of {C}ayley digraphs and covering digraphs},
  journal = {Journal of Algebra},
  volume  = {653},
  year    = {2024},
  pages   = {156--199}
}

@misc{GD,
  author        = {Ghrist, R. and Ding, C.},
  title         = {Precision-graded cohomology and arithmetic persistence for network sheaves},
  year          = {2025},
  eprint        = {2511.00677},
  archivePrefix = {arXiv}
}

@article{GS,
  author  = {Green, E. L. and Schroll, S.},
  title   = {The commuting algebra},
  journal = {Journal of Pure and Applied Algebra},
  volume  = {228},
  year    = {2024},
  pages   = {107536},
  note    = {Article 107536}
}

@article{IM,
  author  = {Ivanov, S. O. and Mukoseev, L.},
  title   = {On diagonal digraphs, {K}oszul algebras and triangulations of homology spheres},
  journal = {Advances in Mathematics},
  volume  = {502},
  year    = {2026},
  pages   = {111163},
  note    = {Article 111163}
}

@misc{K,
  author        = {Kuribayashi, K.},
  title         = {Enriched nerves, interleaving distances and the multiplicative magnitude-path spectral sequence},
  year          = {2026},
  eprint        = {2611.22433},
  archivePrefix = {arXiv}
}

@article{KT,
  author  = {Kishimoto, D. and Tong, Y.},
  title   = {The fundamental group and the magnitude-path spectral sequence of a directed graph},
  journal = {Journal of the London Mathematical Society. Second Series},
  volume  = {112},
  year    = {2025},
  pages   = {e70210},
  note    = {Article e70210}
}

@article{SuwayyidWei2025,
  author  = {Suwayyid, F. and Wei, G.-W.},
  title   = {Persistent commutative algebra on graphs and hypergraphs},
  journal = {Foundations of Data Science},
  volume  = {13},
  year    = {2027},
  pages   = {145-180}
}

@article{Lei08,
  author  = {Leinster, T.},
  title   = {The {E}uler characteristic of a category},
  journal = {Documenta Mathematica},
  volume  = {13},
  year    = {2008},
  pages   = {21--49}
}

@misc{M,
  author        = {Melodia, L.},
  title         = {Persistent magnitude homology for quantitative equational theories},
  year          = {2026},
  eprint        = {2608.21479},
  archivePrefix = {arXiv},
  version       = {v2}
}

@incollection{Q,
  author    = {Quillen, D.},
  title     = {Higher algebraic {$K$}-theory: {I}},
  booktitle = {Algebraic K-theory I},
  series    = {Lecture Notes in Mathematics},
  volume    = {341},
  publisher = {Springer},
  year      = {1973},
  pages     = {85--147}
}

@book{Ro,
  author    = {Rotman, J. J.},
  title     = {An introduction to homological algebra},
  edition   = {2nd},
  series    = {Universitext},
  publisher = {Springer},
  year      = {2009}
}

@article{St,
  author  = {Steinberg, B.},
  title   = {A {P}ride--{G}uba--{S}apir exact sequence for the relation bimodule of an associative algebra},
  journal = {Glasgow Mathematical Journal},
  volume  = {67},
  year    = {2025},
  pages   = {467--474}
}

@article{W,
  author  = {Webb, P.},
  title   = {Resolutions, relation modules and {S}chur multipliers for categories},
  journal = {Journal of Algebra},
  volume  = {326},
  year    = {2011},
  pages   = {245--276}
}

@article{NGR,
  author  = {Nielsen, E. and Gamble, J. K. and Rudinger, K. and Scholten, T. and Young, K. and Blume-Kohout, R.},
  title   = {Gate set tomography},
  journal = {Quantum},
  volume  = {5},
  year    = {2021},
  pages   = {557}
}

@misc{GOP,
  author        = {{Gonzalez De Mendoza} and Ostrove, C. and Proctor, T. and Young, K. and Nielsen, E. and Blume-Kohout, R.},
  title         = {A gauge-invariant theory of small {M}arkovian errors in quantum gate sets},
  year          = {2026},
  eprint        = {2608.14891},
  note          = {arXiv:2608.14891},
  archivePrefix = {arXiv}
}

@article{We,
  author  = {Weil, A.},
  title   = {Remarks on the cohomology of groups},
  journal = {Annals of Mathematics},
  volume  = {80},
  year    = {1964},
  pages   = {149--157}
}

@misc{GLS,
  author        = {Gei{\ss}, C. and Labardini-Fragoso, D. and Schr{\"o}er, J.},
  title         = {Schemes of modules over gentle algebras and laminations of surfaces},
  year          = {2020},
  eprint        = {2005.01073},
  note          = {arXiv:2005.01073},
  archivePrefix = {arXiv}
}

@article{MDP,
  author  = {McDermott, M. J. and Dwaraknath, S. S. and Persson, K. A.},
  title   = {A graph-based network for predicting chemical reaction pathways in solid-state materials synthesis},
  journal = {Nature Communications},
  volume  = {12},
  year    = {2021},
  pages   = {3097},
  note    = {Article 3097}
}

@article{MMR,
  author  = {McDermott, M. J. and McBride, B. C. and Regier, C. E. and Tran, G. T. and Chen, Y. and Corrao, A. A. and Gallant, M. C. and Kamm, G. E. and Bartel, C. J. and Chapman, K. W. and Khalifah, P. G. and Ceder, G. and Neilson, J. R. and Persson, K. A.},
  title   = {Assessing thermodynamic selectivity of solid-state reactions for the predictive synthesis of inorganic materials},
  journal = {ACS Central Science},
  volume  = {9},
  year    = {2023},
  pages   = {1957--1975}
}

@article{YC,
  author  = {Yi, C. and Crosson, E.},
  title   = {Spectral analysis of product formulas for quantum simulation},
  journal = {npj Quantum Information},
  volume  = {8},
  year    = {2022},
  pages   = {37}
}

@article{CSTWZ,
  author  = {Childs, A. M. and Su, Y. and Tran, M. C. and Wiebe, N. and Zhu, S.},
  title   = {Theory of {T}rotter error with commutator scaling},
  journal = {Physical Review X},
  volume  = {11},
  year    = {2021},
  pages   = {011020}
}

@article{TLMWC,
  author  = {Tranter, A. and Love, P. J. and Mintert, F. and Wiebe, N. and Coveney, P. V.},
  title   = {Ordering of {T}rotterization: impact on errors in quantum simulation of electronic structure},
  journal = {Entropy},
  volume  = {21},
  number  = {12},
  year    = {2019},
  pages   = {1218}
}

@misc{ATE,
  author = {Aktar, S. and Tate, R. and Eidenbenz, S.},
  title  = {Structure-aware transformers for learning near-optimal {T}rotter orderings with system-size generalization in {1D} {H}eisenberg {H}amiltonians},
  year   = {2026},
  note   = {Preprint, arXiv:2604.27171}
}

\appendix

\section{Computations and proofs for Section~\ref{sec:example}}\label{app:example}

This appendix contains the computations and the proofs behind the results
(R1) to (R6) of Section~\ref{ss:ex-results}. The notation is that of
Section~\ref{ss:ex-input}.

\subsection{Computations for the matrices}\label{ss:ex-zero}\label{ss:ex-changed}

This subsection contains the computations behind (R1) to (R4).

\emph{Values of $d_V$.} The rotations $R_x$ and $R_y$ generate the group of the $24$ rotations of a
cube. Two parallel paths agree at the tolerance $0$ if and only if their
words give the same rotation. We first determine the values of $d_V$. If two
rotations of $\RR^3$ differ by a rotation by the angle $\psi$, then their
distance is $2\sqrt{1-\cos\psi}$. The rotations of the cube permute its
four diagonals, and $R_x$, $R_y$ are odd permutations. So two words of the
same length differ by an even permutation, that is, by a rotation with
$\psi=2\pi/3$ or $\psi=\pi$ if they differ at all. Hence $d_V$ takes
only the values $0$, $\sqrt6$ and $2\sqrt2$. Since $d_V(x_j,y_j)=\sqrt6$,
all parallel paths agree at the tolerance $\sqrt6$. So $A_\eps=A_0$ for
$\eps<\sqrt6$ and $A_\eps=A_\infty$ for $\eps\ge\sqrt6$. Every bar is
$[0,\sqrt6)$ or $[0,\infty)$. No bar starts at $\sqrt6$. Indeed, the algebra
$A_\infty$ is the path algebra of the chain $0\to 1\to\cdots\to L$, which is
hereditary, so $\Tor_n^{A_\eps}=0$ for $n\ge 2$ and $\eps\ge\sqrt6$. In
degree $0$ the maps of the persistence module are isomorphisms, and in
degree $1$ they are onto by Proposition~\ref{prop:coefficients} and its
naturality in the ideal.

\emph{Classes.} Table~\ref{tab:ex-zero} gives the number $N_0(u,u+\ell)$ of
classes of paths. It is the number of rotations that are given by words of
length $\ell$. For the lengths $6$, $7$ and $8$ it is $12$, the number of
rotations of each parity.

\emph{Degree $2$, simple coefficients.} By Corollary~\ref{cor:betti},
$\beta_1^0(u,z)$ is $2$ for $z=u+1$ and $0$ for the other $z\neq u$. The
number $\beta_2^0(u,z)$ counts the commutativity relations between paths
from $u$ to $z$ that do not follow from relations between shorter paths.
The relations counted in Table~\ref{tab:ex-zero} are those
of~\eqref{eq:ex-relations}, and there is no further one for the lengths $7$
and $8$. So the congruence $\sim_0$ on $Q_6$ is generated by the $13$ pairs
of (R1), and $\sum_{u,z}\beta_2^0(u,z)=13$. No smaller set of pairs
generates it: the pairs of a generating set span the middle term of
Proposition~\ref{prop:coefficients} for $M=S_u$, $N=S_z$, which has
dimension at least $\beta_2^0(u,z)$ by the proof of
Corollary~\ref{cor:betti}.

\emph{Degree $1$, constant coefficients.} The space $H_1(Q_6;k)$ has the
basis $c_j=y_j-x_j$, $j=1,\dots,6$. By Corollary~\ref{cor:rank} the space
$W_0$ of Proposition~\ref{prop:degree1} is spanned by the vectors of the
$13$ pairs. For the first relation of~\eqref{eq:ex-relations}, placed
between the vertices $j-1$ and $j+2$, this vector is $c_j-c_{j+1}+c_{j+2}$.
For the other four it is
\begin{gather*}
c_j+c_{j+1}-c_{j+2}-c_{j+3},\qquad c_j+c_{j+1}+c_{j+2}+c_{j+3},\\
c_j-c_{j+1}-c_{j+2}-c_{j+3}+c_{j+4},\qquad c_1+c_6 .
\end{gather*}
The $13$ vectors generate a subgroup of index $3$ in $H_1(Q_6;\ZZ)$. Indeed,
the linear form $c_j\mapsto(-1)^j$ takes values in $3\ZZ$ on all of them,
and the six vectors $c_j-c_{j+1}+c_{j+2}$ for $j\le 4$ and
$c_j+c_{j+1}+c_{j+2}+c_{j+3}$ for $j\le 2$ have determinant $\pm 3$. By
Theorem~\ref{thm:exact} for the ring $\ZZ$ this gives
\[
H_1(BC_0;\ZZ)\cong\ZZ/3 .
\]
So $\Tor_1^{A_0}(k,k)=0$, and there is no bar of degree $1$, unless $k$ has
characteristic $3$. In characteristic $3$ there is one bar $[0,\sqrt6)$ of
degree $1$. This is the role of the field that the first example of
Section~\ref{ss:examples} shows for $\FF_2$.

\emph{Degree $2$, constant coefficients.} For $k=\FF_p$ with $p=2^{31}-1$
and for $k=\FF_2$ we find $\dim H_2(BC_0;k)=3$, and three bars $[0,\sqrt6)$
of degree $2$. For $k=\FF_3$ there are four.

\emph{Euler characteristic.} By Proposition~\ref{prop:euler} the numbers
of Table~\ref{tab:ex-zero} determine the Euler characteristic of $BC_0$. For
$L=6$ it is $0$. With $\dim H_0=1$, $\dim H_1=0$ and $\dim H_2=3$ over
$\FF_p$, this gives $\sum_{n\ge 3}(-1)^{n+1}\dim H_n(BC_0;\FF_p)=4$. So the
nerve of $C_0$ has homology in degrees above $2$.

\emph{The changed gates.} All matrices of $V'$ are orthogonal. So
$d_{V'}(wpw',wqw')=d_{V'}(p,q)$ for all words $w$, $w'$, and by
Remark~\ref{rem:singlelinkage} the classes of $\sim_\eps$ for $V'$ are the
single-linkage clusters of the matrices $V'_p$. No two parallel paths have
the same matrix, so the algebra of $V'$ at the tolerance $0$ is $kQ_6$.

\emph{Stability.} We have $\lVert V'_a-V_a\rVert=2\sqrt2\sin(\theta/2)$ for
every arrow $a$. So Corollary~\ref{cor:stabmatrices} applies with
$\delta\approx 0.0707$ and gives $\gamma=2L\delta\approx 0.8484$. The values
of $d_V$ are $0$, $\sqrt6$ and $2\sqrt2$. So
Proposition~\ref{prop:stability} shows that the algebra of $V'$ at the
tolerance $s$ is $A_0$ of $V$ for $\gamma\le s<\sqrt6-\gamma$, in particular
for $0.849\le s<1.601$. The computation gives the larger
interval~\eqref{eq:ex-window}, which is more than twice as long.

\emph{Degree $1$, constant coefficients.} By
Proposition~\ref{prop:degree1} all bars of degree $1$ are of the form
$[0,e)$, and there are $b_1(Q_6)=6$ of them, since $W_0=0$ for $V'$. For
$k=\FF_p$ and for $k=\FF_2$ the ends are those of (R4).
The procedure of Proposition~\ref{prop:degree1} keeps, for example, the pair
$(xy^2xy,\,yxy^2x)$ of paths from $0$ to $5$ at the value $0.0694$. So all
six bars end below $0.07$. The shortest relation $yxy=xyx$ holds only from
$0.1144$ on. So the cycles of the underlying graph are filled by long paths
whose matrices are closer to each other than those of $yxy$ and $xyx$.
For $k=\FF_3$ the ends are
$0.0635$ (twice), $0.0664$ (twice), $0.0694$ and $2.2711$. The last bar
ends when two classes of paths of $V$ merge for the first time. It comes
from the group $H_1(BC_0;\ZZ)\cong\ZZ/3$ found above.

\begin{table}[ht]
\centering
\begin{tabular}{ll}
\toprule
$\ell$ & bars of degree $2$ with the coefficients $S_u$, $S_{u+\ell}$\\
\midrule
$3$ & $[0.1144,\dagger)$\\
$4$ & $[0.1355,\dagger)$, $[0.2293,\dagger)$\\
$5$ & $[0.1647,\dagger)$, $[0.0694,0.1144)$, $[0.1298,0.1355)$\\
$6$ & $[0.1542,\dagger)$, twice $[0.0635,0.1647)$, twice $[0.0664,0.1298)$, twice
$[0.0939,0.1144)$,\\
 & $[0.1334,0.2293)$, $[0.1542,0.2293)$, $[0.1698,0.2293)$\\
\bottomrule
\end{tabular}
\caption{The bars of degree $2$ of $V'$ with simple coefficients that start
below $1$. The sign $\dagger$ stands for an end between $2.2711$ and
$2.4225$, which we did not compute.}\label{tab:ex-bars}
\end{table}

\emph{Degree $2$, constant coefficients.} For $k=\FF_p$ six bars start
below $1$, at $0.0939$ (twice), $0.1334$, $0.1542$ (twice) and $0.1698$.
Three of them end at $0.2293$, and three reach the
interval~\eqref{eq:ex-window}, in accordance with $\dim H_2(BC_0;\FF_p)=3$.
Between $2.2711$ and $2.4225$ the classes of $V'$, which are those of $V$
just below $2.2711$, merge in $14$ steps until all parallel paths agree.

\subsection{What the relations determine to first order}\label{ss:ex-first}

This subsection contains the statements behind (R5). We ask how much the
relations determine about a small change of the matrices.
Let $V$ be a representation of $Q$,
and let $\sim$ be a congruence with $V_p=V_q$ whenever $p\sim q$. Let $I$ be
spanned by the differences $p-q$ with $p\sim q$, and $A=kQ/I$. We use the
following notation.
\begin{itemize}
\item $\mathcal E=\bigoplus_a\Hom_k(V_{s(a)},V_{t(a)})$, summed over the
arrows, is the space of first-order changes of the matrices. For
$E\in\mathcal E$ and a path $p=a_1\cdots a_m$ let
\[
\delta_E(p)=\sum_{i=1}^mV_{a_m}\cdots V_{a_{i+1}}\,E_{a_i}\,V_{a_{i-1}}\cdots
V_{a_1}
\]
be the coefficient of $\tau$ in $(V+\tau E)_p$.
\item $\mathfrak g=\bigoplus_z\End_k(V_z)$, summed over the vertices, is the
space of first-order changes of bases, and
$\partial\colon\mathfrak g\to\mathcal E$ is
$\partial(X)_a=X_{t(a)}V_a-V_aX_{s(a)}$.
\item $\Phi(E)$ is the family of the maps $\delta_E(p)-\delta_E(q)$ for
$p\sim q$. We call $\delta_E(p)-\delta_E(q)$ the \emph{first-order
violation} of the relation $p=q$.
\end{itemize}

\begin{corollary}\label{cor:ex-first}
\begin{enumerate}[label=(\roman*)]
\item $\Phi(\partial(X))=0$ for all $X$: a first-order change of bases
violates no relation.
\item If a set of pairs generates $\sim$, then $\Phi(E)=0$ if and only if
$\delta_E(p)=\delta_E(q)$ for all pairs $(p,q)$ of this set.
\item $\mathcal E/\im\partial=\Ext^1_{kQ}(V,V)$ and
$\ker\Phi/\im\partial=\Ext^1_A(V,V)$.
\end{enumerate}
\end{corollary}

\begin{proof}
A telescoping sum gives $\delta_{\partial(X)}(p)=X_{t(p)}V_p-V_pX_{s(p)}$,
which proves (i). The product rule
$\delta_E(pq)=V_q\delta_E(p)+\delta_E(q)V_p$ gives
\[
\delta_E(gph)-\delta_E(gqh)=V_h\bigl(\delta_E(p)-\delta_E(q)\bigr)V_g
\qquad\text{for }p\sim q\text{ and paths }g,\ h.
\]
So the pairs $p\sim q$ with $\delta_E(p)=\delta_E(q)$ form a congruence,
which proves (ii). For (iii), an element $E\in\mathcal E$ defines an
extension of $V$ by $V$ as representations of $Q$. Its matrix at an arrow
$a$ is $\bigl(\begin{smallmatrix}V_a&E_a\\0&V_a\end{smallmatrix}\bigr)$.
This identifies $\mathcal E/\im\partial$ with $\Ext^1_{kQ}(V,V)$,
see~\cite{CB}. Along a path $p$ the extension has the matrix
$\bigl(\begin{smallmatrix}V_p&\delta_E(p)\\0&V_p\end{smallmatrix}\bigr)$. So
it is a module over $A$ if and only if $\Phi(E)=0$, and the classes of the
extensions that are modules over $A$ form $\Ext^1_A(V,V)$.
\end{proof}

So the first-order violations of a generating set of relations determine a
first-order change of the matrices up to first-order changes of bases if and
only if $\Ext^1_A(V,V)=0$. For a group in place of the category
$\Free(Q)/{\sim}$ this is the infinitesimal rigidity of Weil~\cite{We}, and
the second identification in (iii) is Voigt's lemma,
see~\cite[Lemma 2.2]{GLS}.

\emph{The example.} Here $k=\RR$. For $V$ on $Q_6$ and $\sim_0$ we have
$\dim\mathcal E=12\cdot 16=192$ and $\dim\im\partial=110$, so $\dim\Ext^1_{kQ}(V,V)=82$.
The map $E\mapsto(\delta_E(p)-\delta_E(q))$ for the $13$ pairs of (R1) has rank $82$, which is the largest possible rank
by part (i) of Corollary~\ref{cor:ex-first}. Hence
$\Ext^1_{A_0}(V,V)=0$.
The same holds for $Q_L$ with $L=5$, $7$ and
$8$, and it fails for $L\le 4$. The changed input of
Section~\ref{ss:ex-input} is $V'=V+E$ up to terms of second order in
$\theta$, where $E_{x_j}=\theta(0\oplus K_{n_x})G_x$ and
$E_{y_j}=\theta(0\oplus K_{n_y})G_y$. The norms of the first-order violations
of the five relations~\eqref{eq:ex-relations} for this $E$ are $0.1155$,
$0.2309$, $0.1333$, $0.1633$ and $0.1764$. The values of $d_{V'}$ on these
relations are $0.1144$, $0.2293$, $0.1355$, $0.1647$ and $0.1698$. So the
starting points of the bars with an end $\dagger$ for $\ell=3$, $4$ and $5$ in
Table~\ref{tab:ex-bars} are, up to terms of second order in $\theta$, the
sizes of an invariant of $E$ modulo first-order changes of bases.

\begin{remark}\label{rem:ex-layers}
In the last part of (R5) the change is $E_{x_j}=E_xG_x$ and
$E_{y_j}=E_yG_y$ for all $j$, and the change of basis $X$ is the same at
every vertex. We computed the following. For arbitrary matrices $E_x$, $E_y$
there are $32-14=18$ parameters modulo changes of basis, and for $E_x$,
$E_y$ with first row $0$ there are $24-11=13$. The first-order violations of
the relations of $Q_L$ determine $16$ and $12$ of them for $L\ge 4$. The
parameters that are not seen are $E_x=E_y=Y$ with $Y$ commuting with $G_x$
and $G_y$. Such a change is the first-order change of bases $X_j=jY$.
\end{remark}

\subsection{Computations for the measured numbers}\label{ss:ex-numbers}

This subsection contains the statements and computations behind (R6).

\begin{lemma}\label{lem:ex-numbers}
Let $Q$ be a finite acyclic quiver, let $\vin$ and $\vout$ be two of its
vertices, and let $\nu$ be a real function on the set of paths from $\vin$
to $\vout$. For parallel paths $p$, $q$ from $u$ to $z$ let
\[
d_\nu(p,q)=\max_{g,h}\,\lvert\nu(gph)-\nu(gqh)\rvert ,
\]
where $g$ runs over the paths from $\vin$ to $u$ and $h$ over the paths
from $z$ to $\vout$, including the paths of length $0$ if $u=\vin$ or
$z=\vout$. If there is no such pair, let $d_\nu(p,q)=0$.
\begin{enumerate}[label=(\roman*)]
\item $d_\nu$ is a function as in Section~\ref{ss:input}, and
$d_\nu(gph,gqh)\le d_\nu(p,q)$ for all paths $g$, $h$. So the classes of
$\sim_\eps$ are the single-linkage clusters of $d_\nu$, as in
Remark~\ref{rem:singlelinkage}.
\item If $\lvert\nu-\nu'\rvert\le\eta$ for all paths from $\vin$ to
$\vout$, then $\lvert d_\nu-d_{\nu'}\rvert\le 2\eta$. So
Proposition~\ref{prop:stability} applies with $\gamma=2\eta$.
\item If $\nu$ consists of the numbers carried by the paths from $\vin$ to
$\vout$ in a real representation with the space $\RR$ at $\vin$ and at
$\vout$, then $d_\nu$ does not change under changes of basis at the
vertices other than $\vin$ and $\vout$.
\end{enumerate}
\end{lemma}

\begin{proof}
(i) A pair $(g',h')$ for $gph$ gives the pair $(g'g,hh')$ for $p$, with the
same two numbers. So the maximum for $(gph,gqh)$ is taken over a subset of
the pairs for $(p,q)$. Hence a chain of parallel paths with steps of size
at most $\eps$ stays such a chain under whiskering. (ii) For every pair
$(g,h)$ the difference changes by at most $2\eta$. (iii) The numbers do not
change.
\end{proof}

So the barcode of $(\hat Q_L,d_\nu)$ is a function of the measured numbers
alone, and it is stable under errors of these numbers. Two paths agree at
the tolerance $0$ for $d_\nu$ if and only if no experiment that contains
them distinguishes them.

\emph{Tolerance zero.} Table~\ref{tab:ex-numbers} compares the function
$d_\nu$ for the numbers of $\hat V$ with the function $d_{\hat V}$. For
$d_\nu$ there are $153$ classes of paths, and for $d_{\hat V}$ there are
$194$: experiments with at most six gates, one vector $r$ and the covectors
$f_0$, $f_1$ do not separate all matrices. The sum of the numbers
$\beta_2^0$ is $24$ for $d_\nu$ and $26$ for $d_{\hat V}$. For $d_{\hat V}$
the paths between the vertices $0,\dots,6$ give $13$, as in
Appendix~\ref{ss:ex-zero}.

\begin{table}[ht]
\centering
\begin{tabular}{lrrr}
\toprule
paths & number of paths & $\sum\beta_2^0$ for $d_\nu$ & $\sum\beta_2^0$ for
$d_{\hat V}$\\
\midrule
from $\vin$ to a vertex $j$ & $127$ & $0$ & $2$\\
from a vertex $j$ to a vertex $j'$ & $240$ & $16$ & $13$\\
from a vertex $j$ to $\vout$ & $494$ & $8$ & $10$\\
from $\vin$ to $\vout$ & $254$ & $0$ & $1$\\
\bottomrule
\end{tabular}
\caption{The quiver $\hat Q_6$ at the tolerance $0$, for the function
$d_\nu$ of Lemma~\ref{lem:ex-numbers} and for
$d_{\hat V}$.}\label{tab:ex-numbers}
\end{table}

\emph{The changed input.} The numbers $\nu'$ of $\hat V'$ differ from those
of $\hat V$ by less than $0.0761$. With the ends rounded outwards, the
numbers $1$ become numbers in $[0.9706,0.9842]$, the numbers $0$ become
numbers in $[0.0158,0.0294]$, and the numbers $\tfrac12$ become numbers in
$[0.4239,0.5761]$. For $d_{\nu'}$ no two paths agree at the tolerance $0$.
Of the $24$ bars of (R6) that reach the last tolerance, $16$ are for paths
between the vertices $0,\dots,6$ and $8$ for paths to $\vout$, as in
Table~\ref{tab:ex-numbers}.

\emph{The identities in the numbers.} For a relation
of~\eqref{eq:ex-relations}, placed at one of its positions, we computed
$d_{\nu'}$ of its two sides. By position the values are $0.0178$, $0.0329$,
$0.0338$, $0.0169$ for $yxy=xyx$; $0.0343$, $0.0657$, $0.0326$ for
$y^2x^2=x^2y^2$; $0.0341$, $0.0343$, $0.0334$ for $y^4=x^4$; $0.0310$,
$0.0329$ for $yx^3y=xy^3x$; and $0.0007$ for $yx^2y^3=x^3y^2x$.
Table~\ref{tab:ex-answer} gives the largest value for each relation. The
values depend on the position, because the experiments that contain the two
sides do. For the numbers $\nu$ of the ideal gates all these values are $0$.
The matrices of $V'$ are of the form $1\oplus R'$. So for
$r'_\lambda=(1-\Pi)r'+\lambda\Pi r'$ in place of $r'$, with $\Pi=0\oplus 1$,
every difference $\nu'(gph)-\nu'(gqh)$ is multiplied by $\lambda$, and so
are all these values.

\emph{Changes of basis.} Let $B=1\oplus B_0$, where $B_0$ is the upper
triangular matrix with the entries $1$ on the diagonal, $\tfrac12$ above
it and $0$ in the corner, which is far from orthogonal.
Replacing the matrices of $\hat V'$ by $BV'_aB^{-1}$, $Br'$ and
$f_i'B^{-1}$ changes the numbers $\nu'$ by less than $10^{-15}$, which is
the rounding error. So $d_{\nu'}$, the classes and the bars are the same.

\emph{Numbers with errors.} A probability is estimated by a frequency. We
replaced each $\nu'_0(w)$ by the frequency of a sample of $10^4$
repetitions, and $\nu'_1(w)$ by its complement. The largest error of a
number is $\eta=0.0144$. By Lemma~\ref{lem:ex-numbers} and
Proposition~\ref{prop:stability} each class at a tolerance $\eps$ for one
of the two functions is contained in a class at $\eps+2\eta$ for the
other. We confirmed this at the $41$ tolerances. At the last one the
sampled numbers give the same $153$ classes, and the same numbers
$\beta_2$. For $10^6$ repetitions, $\eta=0.0017$, and the same holds.

\emph{First order.} The statements of Appendix~\ref{ss:ex-first} apply to
$\hat V$. Here the relations do not determine everything.

\begin{proposition}\label{prop:ex-contrast}
Let $\Pi=0\oplus 1$ be the projection of $\RR^4$ onto $\RR^3$. For
$\lambda\neq 0$ let $\hat V^\lambda$ be the representation $\hat V$ with
$r$ replaced by $r_\lambda=(1-\Pi)r+\lambda\Pi r$. Then $\hat V^\lambda_p=\hat
V^\lambda_q$ for all parallel paths $p$, $q$ with $\hat V_p=\hat V_q$. For
$L\ge 2$ the first-order change of $\hat V$ in the direction of this family
is not a first-order change of bases. So $\Ext^1_{A_0}(\hat V,\hat V)\neq
0$ for the algebra $A_0$ of $(\hat Q_L,d_{\hat V})$.
\end{proposition}

\begin{proof}
The matrices $G_w$ commute with $\Pi$, and $(1-\Pi)G_wr=(1-\Pi)r$. So
$G_wr_\lambda=(1-\Pi)r+\lambda\Pi G_wr$, and two such vectors are equal if
and only if the vectors $G_wr$ are. For the numbers we get
$f_iG_wr_\lambda=\tfrac12+\lambda(\nu_i(w)-\tfrac12)$ for $i=0$ and $i=1$,
so equal numbers remain equal. The other paths do not involve $r$. The
first-order change is $E$ with $E_a=\Pi r$ for the arrow $a\colon\vin\to
0$ and $E_a=0$ for the other arrows, and $\Phi(E)=0$ by the first part.
Suppose that $E=\partial(X)$. Then $X_jG_x=G_xX_{j-1}$ and
$X_jG_y=G_yX_{j-1}$ for $j=1,\dots,L$. For $j\ge 2$ it follows that $X_j$
commutes with $G_xG_y^{-1}$ and with its conjugate by $G_x$. These are
rotations of order $3$ about two diagonals of the cube, and they generate a
group that acts irreducibly on $\RR^3$. So $X_j=\alpha\oplus\beta$ with
scalars $\alpha$, $\beta$, and then $X_{j-1}=X_j$. Hence all $X_j$ are equal
to one $X=\alpha\oplus\beta$. The arrows to $\vout$ give
$f_0X=X_{\vout}f_0$, so $\alpha=\beta=X_{\vout}$. The arrow $\vin\to 0$
gives $\Pi r=Xr-rX_{\vin}=(X_{\vout}-X_{\vin})r$, which is false, since
$\Pi r$ is not a multiple of $r$. The last statement is
Corollary~\ref{cor:ex-first}.
\end{proof}

The parameter $\lambda$ multiplies the difference between each number
$\nu_i(w)$ and $\tfrac12$ by the same factor. So it is the contrast of the
numbers, and no comparison of two numbers that are equal for $\hat V$ sees
it. For $0<\lambda<1$ the vector $r_\lambda$ is called a depolarized state.

We end with the count for the device of Section~\ref{ss:ex-input}, with
the same change in every layer and one basis, as in
Remark~\ref{rem:ex-layers}. There the first coordinate of $r$ and the
covector $f_0+f_1$ are fixed, and the matrices have the first row
$(1,0,0,0)$: a state has trace $1$, the two probabilities add up to $1$,
and the gates preserve the trace. So a first-order change has $3+4+2\cdot
12=31$ parameters. The changes of basis that keep these conditions are the
matrices $B$ with first row $(1,0,0,0)$. They have $12$ parameters, and $19$
parameters remain modulo changes of basis.
\begin{itemize}
\item The first-order changes of all numbers $\nu_i(w)$ with $w$ of length
at most $4$ determine all $19$ parameters.
\item The first-order changes of the differences $\nu_i(w)-\nu_{i'}(w')$ of
numbers that are equal for $\hat V$ determine $18$ of them, already for
words of length at most $4$. The missing one is the contrast of
Proposition~\ref{prop:ex-contrast}. If only words of the same length are
compared, they determine $17$, for words of length at most $5$; the second
missing one is the parameter $Y$ of Remark~\ref{rem:ex-layers}.
\item The first-order violations of all relations of $\hat V$, including
those between vectors and between matrices, also determine $18$.
\end{itemize}
So for this input the measured differences carry all that the relations
carry to first order, and the relations miss exactly the contrast.

\end{document}